\documentclass[aps,prl,reprint,nobibnotes,10pt,floatfix,amsmath,nofootinbib]{revtex4-2}
\usepackage[T1]{fontenc}
\ifdefined\pdfinclusioncopyfonts
\fi
\ifdefined\pdfgentounicode
  \input{glyphtounicode}
\fi
\usepackage[utf8]{inputenc}
\newif\ifmdpdfspaces
\mdpdfspacestrue  
\ifdefined\pdfinterwordspaceon\else\mdpdfspacesfalse\fi
\newif\ifmdinmath
\ifmdpdfspaces
  \def\mdspaceson{\pdfinterwordspaceon}
  \def\mdspacesinline{\ifmdinmath\else\mdinmathtrue\pdfinterwordspaceoff\aftergroup\pdfinterwordspaceon\fi}
  \def\mdspacesdisplay{\mdinmathtrue\pdfinterwordspaceoff}
  \everymath\expandafter{\the\everymath\mdspacesinline}
  \everydisplay\expandafter{\the\everydisplay\mdspacesdisplay}
  \protected\def\mdfakespace{\pdffakespace}
\else
  \def\mdspaceson{}
  \protected\def\mdfakespace{}
\fi
\ifmdpdfspaces\AddToHook{para/begin}{\mdspaceson}\fi
\ifmdpdfspaces\AddToHook{env/tabular/begin}{\mdspaceson}\fi
\AtBeginDocument{
  \renewcommand{\mdcaptiontitle}[1]{\leavevmode\mdspaceson\mdcaptiontitleorig{#1}}}
\RequirePackage{times}  
\RequirePackage{newtx}  
\usepackage{graphicx}
\usepackage{braket}
\usepackage{upgreek}
\usepackage{xcolor}
\usepackage{booktabs}
\usepackage{adjustbox}
\usepackage{placeins}
\usepackage{fontawesome5}
\usepackage{newunicodechar}
\newunicodechar{ }{~}
\newunicodechar{²}{\textsuperscript{2}}
\newunicodechar{µ}{\ensuremath{\upmu}}
\newunicodechar{⁸}{\textsuperscript{8}}
\newunicodechar{⚑}{\faFlag}
\providecommand{\ket}[1]{\ensuremath{\left|#1\right\rangle}}
\providecommand{\bra}[1]{\ensuremath{\left\langle#1\right|}}

\newcommand{\mdcorrespondinglabel}{Corresponding authors}
\newcommand{\mdllb}{\mathopen{[\mkern-2.75mu[}}
\newcommand{\mdrrb}{\mathclose{]\mkern-2.25mu]}}
\newcommand{\mdcapit}[1]{#1}
\newcommand{\mdcaptiontitle}[1]{\textbf{#1}}  
\newcommand{\mdcaptionstyle}{\small\leftskip=0pt\rightskip=0pt\parfillskip=0pt plus 1fil\parindent=0pt\relax}
\newcommand{\mdturned}[1]{\makebox[\linewidth][c]{\rotatebox{90}{#1}}}  

\makeatletter
\def\mdshrinksection{\@startsection{section}{1}{\z@}%
  {0.8cm \@plus1ex \@minus 0.15cm}{0.5cm \@minus 0.3cm}%
  {\normalfont\small\bfseries\centering}}
\makeatother
\usepackage[hidelinks,pdfencoding=auto,bookmarksopen]{hyperref}
\hypersetup{pdftitle={Flexible quantum error correction in silicon},pdfauthor={IBM Silicon Spin Qubit Team},pdfdisplaydoctitle=true}

\newcommand{\mdtablepart}[1]{\begin{tabular}[t]{@{}l@{}}\textbf{#1}\\}
\newcommand{\mdtablepartend}{\end{tabular}}
\newcommand{\mdtablepartsep}{\hspace{3em}}
\newcommand{\mdbibnobreak}{\interlinepenalty=10000\relax}
\newcommand{\mdedtablecols}{\setlength{\tabcolsep}{9pt}}
\newcommand{\mdedtop}{\par\vspace*{\fill}}
\newcommand{\mdedbottom}{\par\vspace*{\fill}\penalty-100\relax}

\newcommand{\mdstackc}[1]{\begin{tabular}[b]{@{}c@{}}#1\end{tabular}}
\newcommand{\mdstackr}[1]{\begin{tabular}[b]{@{}r@{}}#1\end{tabular}}
\newcommand{\mdmethodsrefname}{Methods references}
\newcommand{\mdreffig}[1]{\ifcsname mdfig:#1\endcsname\csname mdfig:#1\endcsname\else\textbf{??}\fi}
\newcommand{\mdreftab}[1]{\ifcsname mdtab:#1\endcsname\csname mdtab:#1\endcsname\else\textbf{??}\fi}
\newcommand{\mdseclabel}[1]{\hypertarget{mdsec:#1}{}}
\newcommand{\mdrefsec}[1]{\ifcsname mdsec:#1\endcsname\csname mdsec:#1\endcsname\else\textbf{??}\fi}
\newcommand{\sirefprefix}{S}
\newcommand{\mdsifiglabel}[1]{Supplementary Fig.~\mdreffig{#1}.}
\newcommand{\mdsitablabel}[1]{Supplementary Table~\mdreftab{#1}.}
\makeatletter
\newcommand{\mdpg}[1]{\protected@write\@auxout{}{\string\mdpgrec{#1}{\thepage}}}
\newcommand{\mdpgrec}[2]{}
\let\bibliography@latex\@gobble
\let\bibliographystyle@latex\@gobble
\def\NAT@bibsetnum#1{\setlength{\topsep}{\z@}\NATx@bibsetnum{#1}}
\AtBeginDocument{\def\NAT@space{}\def\NAT@penalty{\nobreak}}
\RequirePackage{etoolbox}
\AtBeginDocument{\patchcmd{\@citex}{--\NAT@penalty}{\hbox{--}\NAT@penalty}{}{\PackageWarningNoLine{md2tex}{citation range dash not patched}}\patchcmd{\@citex}{--\NAT@penalty}{\hbox{--}\NAT@penalty}{}{}}
\makeatother
\expandafter\def\csname mdfig:MHA\endcsname{S1}
\expandafter\def\csname mdfig:dci\endcsname{S7}
\expandafter\def\csname mdfig:defcompare\endcsname{S3}
\expandafter\def\csname mdfig:fig1\endcsname{1}
\expandafter\def\csname mdfig:fig2\endcsname{2}
\expandafter\def\csname mdfig:fig3\endcsname{3}
\expandafter\def\csname mdfig:fig4\endcsname{4}
\expandafter\def\csname mdfig:fig713\endcsname{4}
\expandafter\def\csname mdfig:fig713traj\endcsname{5}
\expandafter\def\csname mdfig:fig913heralds\endcsname{S5}
\expandafter\def\csname mdfig:fig913shor\endcsname{6}
\expandafter\def\csname mdfig:fig913surf\endcsname{1}
\expandafter\def\csname mdfig:fig913surftraj\endcsname{2}
\expandafter\def\csname mdfig:fig919\endcsname{7}
\expandafter\def\csname mdfig:figZ2decomp\endcsname{3}
\expandafter\def\csname mdfig:figstab\endcsname{8}
\expandafter\def\csname mdfig:leakydem\endcsname{S4}
\expandafter\def\csname mdfig:microscopics\endcsname{S2}
\expandafter\def\csname mdfig:op_errors_microscopic\endcsname{9}
\expandafter\def\csname mdfig:proj_larger_codes\endcsname{10}
\expandafter\def\csname mdfig:shorinitleak\endcsname{S6}
\expandafter\def\csname mdtab:durations\endcsname{1}
\expandafter\def\csname mdtab:logical_error_rates\endcsname{S1}
\expandafter\def\csname mdtab:repetition_code_lambdas\endcsname{S2}
\expandafter\def\csname mdsec:Ancilla-initialization leakage\endcsname{\hyperlink{mdsec:S5.C}{S5.C}}
\expandafter\def\csname mdsec:Detector-event fraction\endcsname{\hyperlink{mdsec:S3}{S3}}
\expandafter\def\csname mdsec:Leakage-aware DEM construction\endcsname{\hyperlink{mdsec:S4}{S4}}
\expandafter\def\csname mdsec:Logical performance\endcsname{\hyperlink{mdsec:S5}{S5}}
\expandafter\def\csname mdsec:Memoryless noise\endcsname{\hyperlink{mdsec:S2.C}{S2.C}}
\expandafter\def\csname mdsec:Metastable charge configurations\endcsname{\hyperlink{mdsec:S6}{S6}}
\expandafter\def\csname mdsec:Operation error attribution\endcsname{\hyperlink{mdsec:S2.G}{S2.G}}
\expandafter\def\csname mdsec:Operation performance\endcsname{\hyperlink{mdsec:S2}{S2}}
\expandafter\def\csname mdsec:Purity benchmarking\endcsname{\hyperlink{mdsec:S2.E}{S2.E}}
\expandafter\def\csname mdsec:RB of (D)RIL operations\endcsname{\hyperlink{mdsec:S2.F}{S2.F}}
\newcommand{\mdnote}[1]{\textcolor{red}{$\blacktriangleright$}}
\begin{document}
\makeatletter
\def\mdabstractwidth{\frontmatter@abstractwidth}
\makeatother
\let\mdaddcontentsline\addcontentsline
\renewcommand{\addcontentsline}[3]{}
\title{\mdspaceson Flexible quantum error correction in silicon}
\begin{abstract}
Quantum computers are expected to solve problems intractable for conventional machines, but their information is fragile.
Quantum error-correcting codes~\cite{raussendorf2007,krinner2022,zhao2022,eickbusch2025,eickbusch2026,atomcomputing2026,acharya2025,bluvstein2024,steane1996,bombin2006,paetznick2026,shor1995,chen2021,mcewen2021,takeda2022,vanriggelen2022,undseth2026} address this fragility by encoding information redundantly across many physical qubits and repeatedly checking for errors with multi-qubit measurements that leave the encoded information intact.
This requires both many qubits and the ability to realize the specific interactions each code demands.
Cryogenically controlled~\cite{abraham2026,xue2021} silicon spin qubits can be manufactured~\cite{zwerver2022,george2025,vancaekenberghe2026} and integrated at scale~\cite{abraham2026}, but their dense wiring requirements steer system designs toward quasi-one-dimensional arrays~\cite{abraham2026,george2025,li2026,tang2026,chadwick2025}, raising concerns about whether the requisite interactions are achievable.
Here we demonstrate multi-round quantum error correction with three distinct codes (surface~\cite{raussendorf2007,krinner2022,zhao2022,acharya2025,eickbusch2025,eickbusch2026,atomcomputing2026,bluvstein2024}, color~\cite{steane1996,bombin2006,bluvstein2024,paetznick2026}, and concatenated~\cite{shor1995,paetznick2026}) on an exchange-only silicon processor whose native swap operation dynamically reconfigures connectivity.
We additionally show that leakage can be effectively mitigated and, once detected, converted into more easily corrected erasure errors~\cite{ma2023,chou2024}.
We use repetition codes~\cite{chen2021,mcewen2021,acharya2025,atomcomputing2026,takeda2022,vanriggelen2022} to suppress logical errors to fewer than one per million rounds of syndrome extraction, consistent with an error model parameterized with local characterization data.
Finally, complementary stability experiments~\cite{gidney2022,eickbusch2026} reveal rare, spatially localized but time-correlated errors that the model does not capture.
These results demonstrate that manufacturable silicon arrays can support flexible, repeated error correction, and represent continued progress toward understanding their system-level performance.
\end{abstract}
\author{IBM Silicon Spin Qubit Team}
\thanks{\mdcorrespondinglabel: Jacob Z. Blumoff, Jim W. Harrington, Thaddeus D. Ladd, Matthew D. Reed.}
\affiliation{IBM Research, Malibu, CA, USA}
\maketitle
\thispagestyle{plain}
\mdspaceson


Quantum error correction (QEC) has a geometry problem.\mdpg{21}
Measurement of a code's stabilizers requires specific multi-qubit interactions, but a quantum processor's physical arrangement determines which qubits may interact directly.\mdpg{22}
A well-known approach to this challenge is based on topological codes that require only experimentally convenient nearest-neighbor interactions~\cite{raussendorf2007} and map naturally onto 2D arrays of physical qubits~\cite{krinner2022,zhao2022,acharya2025}.\mdpg{23}
These codes are relatively resource-inefficient, however, motivating interest in higher-rate codes that are typically incompatible with strictly nearest-neighbor connectivity~\cite{breuckmann2021,tremblay2022,bravyi2024}.\mdpg{24}
Hardware options for such nonlocal interactions include long-range couplers~\cite{yoder2025}, electrostatic shuttling~\cite{paetznick2026}, optical tweezers~\cite{bluvstein2024,atomcomputing2026}, and SWAP-based qubit movement, where neighboring stationary qubits trade quantum states~\cite{gottesman2000,eickbusch2025}.\mdpg{25}
Software-reconfigurable options may be advantageous as new error-correcting codes are rapidly emerging~\cite{breuckmann2021,bravyi2024,yoder2025}, particularly if such reconfiguration does not sacrifice operation speed, because they enlarge the design space of codes, schedules, and layouts.\mdpg{26}

Exchange-only qubits in silicon offer a promising route to the scale QEC requires, but face an acute version of this geometry problem.\mdpg{29}
In the implementation here, each qubit is encoded in three electron spins~\cite{divincenzo2000} that are confined in gate-defined Si/SiGe heterostructure quantum dots.\mdpg{30}
The devices are manufacturable with industrial semiconductor processes~\cite{zwerver2022,george2025,vancaekenberghe2026} and their control is naturally suited to nanosecond-scale pulses generated by scalable cryoCMOS~\cite{abraham2026}.\mdpg{31}
The gate electrodes have sub\nobreakdash-100~nm features, however, so routing a control line to each one favors either sparse~\cite{boter2022,siegel2026,chow2026a} or quasi-one-dimensional layouts~\cite{abraham2026,george2025,li2026,tang2026,chadwick2025}.\mdpg{32}
Dedicated coupling hardware, such as ``jellybean'' quantum dots~\cite{wang2023}, microwave resonators~\cite{dijkema2025}, or shuttling lanes~\cite{kunne2024,undseth2026,boter2022,siegel2026,chow2026a,tang2026}, could relax this geometric constraint but add new control, fabrication, and integration challenges.\mdpg{33}
Exchange-only qubits instead support a homogeneous, SWAP-based approach to coupling distant qubits that requires no additional hardware.\mdpg{34}
The exchange interaction directly realizes a swap between neighboring spins~\cite{divincenzo2000}, and sequences of these primitives rapidly swap encoded qubits (SWAP)~\cite{weinstein2023}.\mdpg{35}
The cost of this approach, increased circuit depth, need not preclude large-scale QEC if SWAP has sufficiently low error~\cite{gottesman2000}.\mdpg{36}

Here, we implement repeated error correction with three distinct quantum codes in a quasi-one-dimensional exchange-only device.\mdpg{39}
SWAP-based data movement provides the required nonlocal interactions.\mdpg{40}
Our experiments use an integrated quantum processing unit similar to that described previously~\cite{abraham2026} (qubit chip, cryoCMOS controller, and superconducting ribbon cable; Fig.~1a,b) but with reduced magnetic noise and improved calibration.\mdpg{41}
Leakage errors are mitigated with conditional reset operations~\cite{fong2011,abraham2026}, a variation of which heralds erasure location information that is used to reduce the decoded logical error.\mdpg{42}
Using repetition-code memory and stability experiments, we investigate error rates inaccessible to our quantum codes, finding in the latter case rare but time-correlated errors not revealed by local measures of performance.\mdpg{43}
All results are compared with the predictions of a single event-based model.\mdpg{44}

\begin{figure*}[tbp]
{\centering\includegraphics[width=\textwidth,height=0.6\textheight,keepaspectratio]{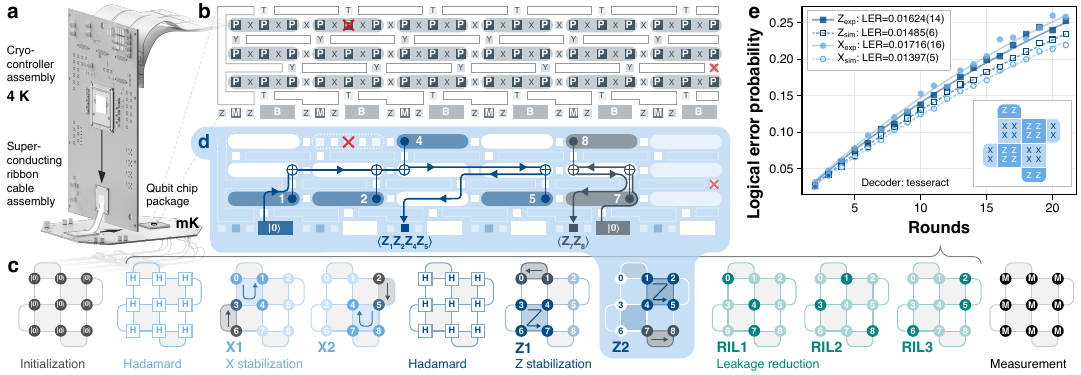}\par}
\par\smallskip
\mdcaptionstyle
\mdcaptiontitle{\textbf{\mdcapit{Fig.~1 \textbar{} Surface-code quantum error correction with exchange-only qubits.}}}
\textbf{\mdcapit{a,}}
\mdcapit{Illustration of the integrated quantum processing unit.}
\mdcapit{A 4~K cryoCMOS controller generates all time-varying signals for logic, movement, dynamical decoupling (DD), and state preparation and measurement (SPAM).}
\mdcapit{Nanosecond-scale voltage pulses implement calibrated pairwise exchange, while slower shifts enact SPAM; a high-density superconducting ribbon cable routes these signals to the mK-temperature exchange-only qubit chip.}
\textbf{\mdcapit{b,}}
\mdcapit{The chip comprises 54 dots in three rails and can form up to 18 exchange-only triple-dot qubits.}
\mdcapit{Red Xs mark defects in the device used here, which disable one qubit and one inter-qubit coupling gate.}
\textbf{\mdcapit{c,}}
\mdcapit{Surface-code schedule.}
\mdcapit{Each error-correction round comprises four syndrome-extraction (SE) waves and three leakage-reduction-unit (LRU) waves.}
\mdcapit{Each SE wave concurrently measures one weight\nobreakdash-2 and one weight\nobreakdash-4 parity check, while each LRU wave acts on three data qubits.}
\mdcapit{The first two SE waves measure \mdfakespace{}$X$\mdfakespace{} stabilizers and the last two measure \mdfakespace{}$Z$\mdfakespace{} stabilizers, with blockwise Hadamard gates changing basis.}
\mdcapit{We realize \mdfakespace{}$\ket{0}_{\mathrm{L}}$\mdfakespace{} and \mdfakespace{}$\ket{+}_{\mathrm{L}}$\mdfakespace{} memories by preparing and measuring data qubits in the \mdfakespace{}$Z$\mdfakespace{} and \mdfakespace{}$X$\mdfakespace{} bases, respectively.}
\mdcapit{Numbers identify data qubits; arrows indicate interaction order.}
\textbf{\mdcapit{d,}}
\mdcapit{Interaction trajectories of ancillae during the Z2 parity-check wave.}
\mdcapit{Solid paths show SWAP-based ancilla movement from initialization to sequential data-qubit interactions to measurement, starting and ending on the front rail.}
\mdcapit{The full circuit, interaction/stabilizer diagrams, and stepwise trajectory decomposition appear in Extended Data~Figs.~\mdreffig{fig913surf}, \mdreffig{fig913surftraj} and \mdreffig{figZ2decomp}, respectively.}
\textbf{\mdcapit{e,}}
\mdcapit{Surface-code logical error probability (LEP) versus number of error-correction rounds.}
\mdcapit{Filled points are experimental results decoded with \texttt{\mdfakespace{}tesseract}~\cite{beni2025}; hollow points are identically decoded event-based simulations.}
\mdcapit{Solid and dashed curves fit \mdfakespace{}$2\cdot\mathrm{LEP}=1-\left(1-2\cdot\mathrm{LER}\right)^{n_{\mathrm{rounds}}}$\mdfakespace{} to experiment and simulation, respectively.}
\mdcapit{Both \texttt{\mdfakespace{}tesseract} and cMWPM~\cite{higgott2025} use detecting reset-if-leaked heralds; their fitted experimental and simulated LERs are in Supplementary Table~\mdreftab{logical_error_rates}.}
\mdcapit{Quoted uncertainties are \mdfakespace{}$\pm 1\sigma$\mdfakespace{} from bootstrap resampling of round counts (Methods).}
\par
\end{figure*}

\pdfbookmark[0]{Flexible quantum error correction}{mdbookmark.75}
\section*{Flexible quantum error correction}

We first demonstrate a logical memory using the distance\nobreakdash-3 rotated surface code ($\mdllb 9,1,3\mdrrb _{\mathrm{surface}}$), a standard benchmark for systems of this scale~\cite{krinner2022,zhao2022,acharya2025}.\mdpg{78}
\begin{figure*}[tbp]
{\centering\includegraphics[width=\textwidth,height=0.6\textheight,keepaspectratio]{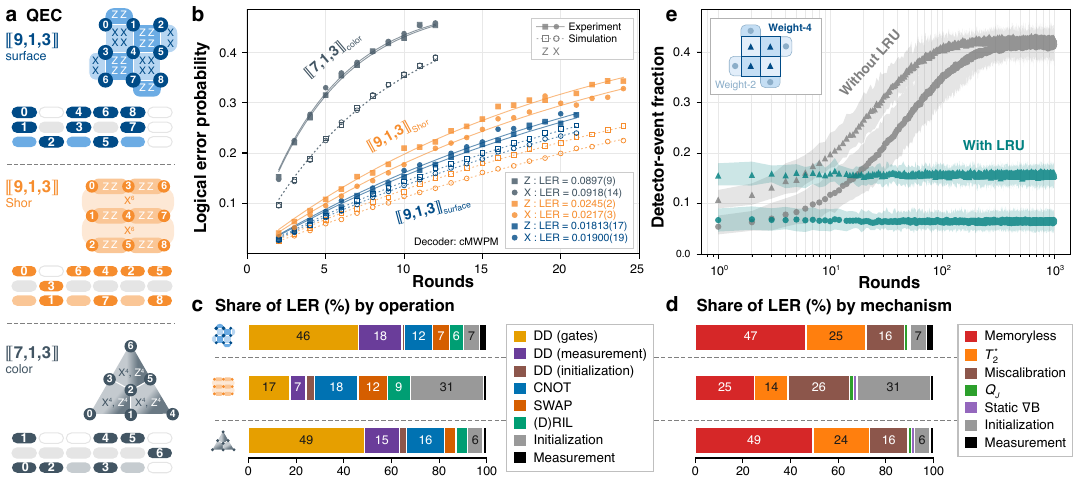}\par}
\par\smallskip
\mdcaptionstyle
\mdcaptiontitle{\textbf{\mdcapit{Fig.~2 \textbar{} Flexible quantum error correction, error attribution, and leakage control.}}}
\textbf{\mdcapit{a,}}
\mdcapit{Stabilizer diagrams and qubit mappings for the \mdfakespace{}$\mdllb 9,1,3\mdrrb _{\mathrm{surface}}$, \mdfakespace{}$\mdllb 9,1,3\mdrrb _{\mathrm{Shor}}$, and \mdfakespace{}$\mdllb 7,1,3\mdrrb _{\mathrm{color}}$\mdfakespace{} codes.}
\mdcapit{Adjacent to each is the associated device map; dark sites are data-qubit home locations, lighter sites support ancilla preparation and measurement, gray sites provide routing space, and white sites are unused.}
\mdcapit{Data qubits occasionally move away from home during syndrome extraction.}
\mdcapit{In \mdfakespace{}$\mdllb 7,1,3\mdrrb _{\mathrm{color}}$, data-qubit location 0 also supports ancilla preparation.}
\textbf{\mdcapit{b,}}
\mdcapit{Logical error probability (LEP) versus round for \mdfakespace{}$X$- and \mdfakespace{}$Z$-basis memory experiments for each code.}
\mdcapit{Filled points are experimental results decoded with cMWPM and solid curves are constant per-round logical-error fits; hollow points and dotted curves are the identically decoded event-based simulation and its fits.}
\mdcapit{Fitted experimental and simulated LERs for all codes and both decoders are in Supplementary Table~\mdreftab{logical_error_rates}.}
\mdcapit{Surface-code decoding uses detecting reset-if-leaked heralds; the color and Shor circuits use non-detecting reset-if-leaked sequences and have no heralds.}
\mdcapit{Colors identify code and markers identify preparation basis.}
\textbf{\mdcapit{c, d,}}
\mdcapit{LER attribution for each code within the (c) qubit-operation error model and (d) microscopic error model; panel d allocates each operation's contribution in proportion to its microscopic error attribution (Extended Data~Fig.~\mdreffig{op_errors_microscopic}b).}
\mdcapit{Operation contributions are Shapley values (Methods); LERs are decoded with \texttt{\mdfakespace{}tesseract}.}
\textbf{\mdcapit{e,}}
\mdcapit{Mean surface-code detector-event fraction (DEF) versus round with (teal) and without (gray) leakage reduction.}
\mdcapit{Circles and triangles denote weight\nobreakdash-2 and weight\nobreakdash-4 detectors, respectively.}
\mdcapit{Markers average DEF over detectors of equal weight and both preparation bases; shaded regions show the corresponding minimum-to-maximum range.}
\mdcapit{DEF remains roughly constant through 1,000 rounds with leakage-reduction units, whereas omitting them causes rapid growth from leakage accumulation.}
\mdcapit{First- and last-round detectors are excluded for clarity.}
\par
\end{figure*}
The surface code is an intrinsically two-dimensional code, favoring a checkered grid of data and ancilla qubits, quite unlike the quasi\nobreakdash-1D layout of our quantum dots.\mdpg{79}
Our implementation, sustained over many rounds of syndrome extraction, uses nine data qubits and five additional qubits for ancillae, no more than two of which hold meaningful states concurrently.\mdpg{80}
We divide each round of error correction into seven sequential ``waves'' (Fig.~1c,d).\mdpg{81}
The first four measure stabilizers, two in the \mdfakespace{}$X$\mdfakespace{} basis and then two in the \mdfakespace{}$Z$\mdfakespace{} basis, with blockwise Hadamard gates between them.\mdpg{82}
The following three waves perform heralded leakage reduction (elaborated below).\mdpg{83}
The rounds are bracketed by initialization and measurement of the data qubits, in the \mdfakespace{}$Z$\mdfakespace{} basis for the \mdfakespace{}$\ket{0}_{\mathrm{L}}$\mdfakespace{} memory and in the \mdfakespace{}$X$\mdfakespace{} basis for the \mdfakespace{}$\ket{+}_{\mathrm{L}}$\mdfakespace{} memory.\mdpg{84}
We decode the syndrome data using both \texttt{\mdfakespace{}tesseract}~\cite{beni2025} and correlated minimum-weight perfect matching (cMWPM)~\cite{higgott2025}, with leakage-aware detector error models (DEMs)~\cite{gidney2021} derived from the model described in Methods.\mdpg{85}
The resulting logical error probability is well described by a constant per-round error, yielding a basis-averaged logical error rate (LER) of 0.01670(10) (using \texttt{\mdfakespace{}tesseract}, Fig.~1e).\mdpg{86}
We simulate this LER with an ``event-based'' model that treats errors as appropriately weighted stochastic Pauli or leakage events and is parameterized only by local characterizations (Methods).\mdpg{87}
It predicts an LER of 0.01441(4).\mdpg{88}
These results use the leakage heralds in decoding; doing so reduces the basis-averaged LER by approximately 15\% (Supplementary Fig.~\mdreffig{fig913heralds}).\mdpg{89}
We examine this trade in more depth with repetition codes below.\mdpg{90}

The flexibility granted by our native SWAP operation allows us to efficiently implement two additional codes whose natural geometries also differ from our quasi\nobreakdash-1D array: the Steane color code ($\mdllb 7,1,3\mdrrb _{\mathrm{color}}$)~\cite{steane1996,bombin2006}, and the concatenated Shor code ($\mdllb 9,1,3\mdrrb _{\mathrm{Shor}}$)~\cite{shor1995} (Fig.~2a).\mdpg{94}
The color code favors a triangular lattice and requires flagged stabilizers~\cite{chao2018,chow2026b}.\mdpg{95}
The flag operations effectively halve stabilizer parallelism, so the color code needs six syndrome waves and a substantially deeper circuit than the surface code (Extended Data Figs. \mdreffig{fig713} and \mdreffig{fig713traj}).\mdpg{96}
The Shor code is implemented in only three syndrome waves (Extended Data Fig. \mdreffig{fig913shor}) but uses weight\nobreakdash-6 stabilizers that, like those of recent high-rate codes \cite{bravyi2024}, require nonlocal interactions.\mdpg{97}
Both implementations use unheralded leakage reduction, and the color code also uses \mdfakespace{}$X$-controlled-NOT (XCNOT) operations \cite{abraham2026}.\mdpg{98}
They otherwise use the same qubit control primitives as the surface code.\mdpg{99}
With cMWPM decoding (Fig.~2b), the Shor code performs similarly to the surface code, with basis-averaged LERs of 0.02312(17) and 0.01857(13), respectively, while the color code performs substantially worse at 0.0908(9).\mdpg{100}
For each code, the \mdfakespace{}$X$- and \mdfakespace{}$Z$-basis LERs are similar.\mdpg{101}

We again compare these results to our event-based model.\mdpg{130}
The model has no code-dependent adjustments.\mdpg{131}
Simulated syndrome data are decoded identically to the experimental data; in both cases all DEMs are derived from this common model.\mdpg{132}
We find the model predicts the surface-code LER to within 18\% (Fig.~2b), but underestimates the Shor- and color-code results (by up to 42\% and 38\%, respectively).\mdpg{133}
For our Shor circuit, differences in how the entangling gates back-propagate Pauli errors from leaked ancillae introduce hook errors that the decoder can turn into logical errors, making the circuit particularly sensitive to ancilla initialization into leaked states (Supplementary Information).\mdpg{134}
Degradation of that initialization is directionally consistent with the observed sensitivity of assignment error to context.\mdpg{135}
The model also underestimates DRIL error relative to measurement (Extended Data~Fig.~\mdreffig{op_errors_microscopic}b).\mdpg{136}
An ad hoc increase in simulated ancilla initialization error (\textit{not} applied in the presented results) reduces this discrepancy and improves model–hardware agreement in DEFs and LERs across all codes.\mdpg{137}

We attribute simulated logical error for each code in two ways: to qubit operations (via the event-based model, Fig.~2c) and to microscopic noise sources (Fig.~2d).\mdpg{139}
The microscopic model rests on separate one- and two-qubit simulations of all exchange operations and magnetic fields within each gate, translated to event errors (see Extended Data~Fig.~\mdreffig{op_errors_microscopic} and Supplementary Fig.~\mdreffig{microscopics}).\mdpg{140}
We find that the surface-code logical error rates are principally limited in the operation attribution by dynamical decoupling (DD) during gates (about 46\%) and in the microscopic attribution by memoryless noise (about 47\%), i.e.\@ pulse-to-pulse fluctuations of the exchange angle too fast to be refocused by DD (Supplementary Information).\mdpg{141}
Less than 15\% of the logical error rate is attributed to SWAP error in every code, despite the routing overhead each code's schedule requires.\mdpg{142}

\pdfbookmark[0]{Qubit state leakage}{mdbookmark.145}
\section*{Qubit state leakage}

Accurate model–hardware agreement requires explicit treatment of spin-state leakage.\mdpg{147}
Such leakage arises when single-spin flips transfer population out of the decoherence-free subsystem (DFS) encoding, and can also be understood as a logical error of this inner encoding.\mdpg{148}
It is distinct from energetic leakage into undesired excited states or degrees of freedom, common in many other qubit modalities~\cite{mcewen2021,chow2024}.  Energetic leakage is possible in our system~\cite{sala2018} but is strongly suppressed by the large energy splittings attained in these devices~\cite{abraham2026}.\mdpg{149}
Loss of the qubit-carrying particle (e.g.\@ an atom, ion, or photon)~\cite{chou2024,chow2024} is also sometimes described as leakage, but not here.\mdpg{150}
For exchange-only qubits, spin-state leakage is a major error mechanism, accounting for up to about 50\% of some operations' error.\mdpg{151}

\begin{figure*}[tbp]
{\centering\includegraphics[width=\textwidth,height=0.6\textheight,keepaspectratio]{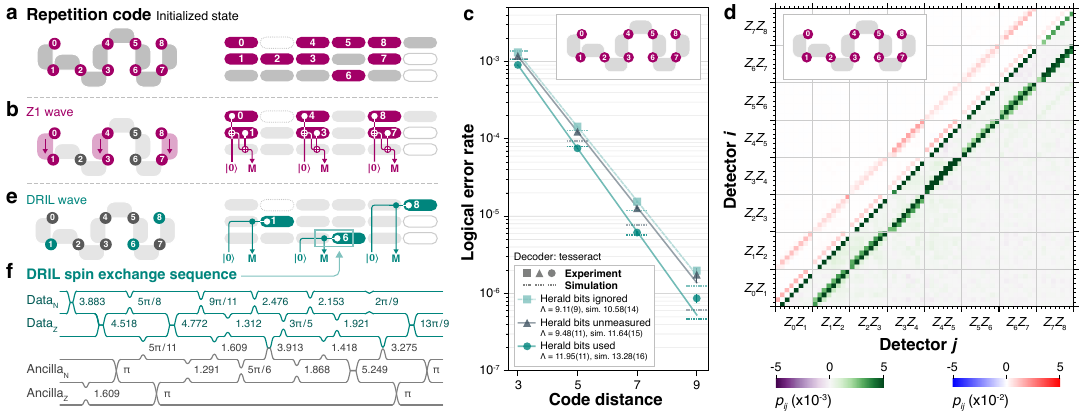}\par}
\par\smallskip
\mdcaptionstyle
\mdcaptiontitle{\textbf{\mdcapit{Fig.~3 \textbar{} Repetition codes and heralded leakage detection.}}}
\textbf{\mdcapit{a,}}
\mdcapit{Stabilizer diagram and data-qubit home locations for the repetition code.}
\textbf{\mdcapit{b,}}~\mdcapit{Stabilizer and interaction diagrams for a representative syndrome-extraction wave of the distance\nobreakdash-9 repetition code.}
\mdcapit{We execute concurrent parity checks with three mobile ancillae; the diagram shows SWAP-based routing between entangling operations.}
\textbf{\mdcapit{c,}}
\mdcapit{Logical error rate (LER) versus code distance.}
\mdcapit{Lower-distance results come from all contiguous odd-distance subsets of the distance\nobreakdash-9 data; markers show the equal-weight subset mean at each distance.}
\mdcapit{Lines are maximum-likelihood fits of the underlying logical-failure counts to \mdfakespace{}$C/\Lambda^{(d+1)/2}$; horizontal bars are the event-based model's simulated distance means.}
\mdcapit{Quoted uncertainties are \mdfakespace{}$\pm 1\sigma$\mdfakespace{} from bootstrap resampling of round counts (Methods).}
\mdcapit{All data are decoded with \texttt{\mdfakespace{}tesseract}.}
\mdcapit{Leakage-heralding bits are either supplied to the decoder, measured but omitted from decoding, or not measured; the first two use the same underlying data while the last is a distinct circuit.}
\mdcapit{Experimental and simulated \mdfakespace{}$\Lambda$\mdfakespace{} and LER values for both decoders are in Supplementary Tables~\mdreftab{repetition_code_lambdas} and \mdreftab{logical_error_rates}.}
\textbf{\mdcapit{d,}}
\mdcapit{Pairwise detector-correlation probabilities \mdfakespace{}$p_{ij}$\mdfakespace{}~\cite{chen2021} for the distance\nobreakdash-9 experiment with seven rounds of syndrome extraction.}
\mdcapit{Axes are grouped by the eight parity checks, with detector rounds time-ordered within each group.}
\mdcapit{The diagonal is omitted.}
\mdcapit{Both triangles contain the same data; the lower-right uses a \mdfakespace{}$10\times$\mdfakespace{} expanded color scale to examine weaker correlations.}
\textbf{\mdcapit{e,}}
\mdcapit{A representative leakage-reduction wave showing three concurrent detecting reset-if-leaked (DRIL) operations.}
\mdcapit{Three such waves are performed per round of the distance\nobreakdash-9 repetition code.}
\textbf{\mdcapit{f,}}
\mdcapit{Exchange-pulse sequence for a DRIL operation.}
\mdcapit{Each line represents a spin, deviations represent exchange interactions, and numbers indicate exchange angles in radians.}
\mdcapit{The depicted implementation comprises 26 exchange pulses scheduled in 30 time slots.}
\par
\end{figure*}
We mitigate the impact of leakage with two principal tools.\mdpg{155}
First, our entangling sequences are engineered so that leakage cannot spread from ancillae onto data qubits. Leakage can still pass in the opposite direction, from data qubits onto ancillae, and a leaked ancilla can still cause ordinary, non-leakage errors on the data qubits with which it interacts (Supplementary Information).\mdpg{156}
Second, leakage-reduction units (LRUs) periodically remove accumulated leakage.\mdpg{157}
LRUs realize the identity for states within the DFS but reset leaked states to the encoded space, converting leakage into Pauli errors that the code can correct~\cite{fong2011}.\mdpg{158}
Each LRU consists of initializing a fresh ancilla, routing it into position as necessary, and performing a reset-if-leaked (RIL) exchange sequence between it and a data qubit~\cite{abraham2026}.\mdpg{159}
We examine the effectiveness of the LRUs by repeating the \mdfakespace{}$\mdllb 9,1,3\mdrrb _{\mathrm{surface}}$\mdfakespace{} experiment with LRUs omitted.\mdpg{160}
When LRUs are included, we find stable DEFs out to 1,000 rounds of syndrome extraction, while without LRUs, DEF grows rapidly (Fig.~2e).\mdpg{161}
This behavior indicates the critical need for LRUs in repeated exchange-only QEC.\mdpg{162}

\pdfbookmark[0]{Lower error rates with repetition codes}{mdbookmark.164}
\section*{Lower error rates with repetition codes}

We have seen that a variety of QEC codes with different natural geometries can be flexibly scheduled on our hardware.\mdpg{166}
The results presented so far also give us no clear reason to doubt that low-distance code performance can be understood with simple error models.\mdpg{167}
As codes scale, however, a critical consideration is whether unanticipated spatially or temporally correlated errors impede scaling with code distance.\mdpg{168}
Rare correlated errors, if present, might barely affect average gate performance and escape local characterization~\cite{mcewen2022,eickbusch2026}.\mdpg{169}
However, because a finite-distance code can correct only a limited number of errors at once, rare correlated behavior can dominate at the low logical error rates that large systems require.\mdpg{170}
Repetition-code memory experiments provide higher sensitivity to correlated events~\cite{chen2021,acharya2025}.\mdpg{171}
Critically, they use the same operations and scheduling as our quantum codes (SPAM, movement, entangling gates, and leakage reduction) and should therefore be sensitive to error mechanisms that appear in relevant contexts.\mdpg{172}

We implement repetition codes up to distance 9 using a total of 15 qubits with schedules similar to those used for the quantum codes (Fig.~3a,b and Extended Data~Fig.~\mdreffig{fig919}).\mdpg{206}
Values quoted here are decoded with \texttt{\mdfakespace{}tesseract}.\mdpg{207}
With unheralded leakage reduction, we observe \mdfakespace{}$\mathrm{LER} = {1.8(4)\times 10^{-6}}$\mdfakespace{} at \mdfakespace{}$d = 9$\mdfakespace{} (Fig.~3c).\mdpg{208}
A fit of LER versus distance gives an error-suppression factor \mdfakespace{}$\Lambda = 9.48(11)$, the factor by which LER falls each time the distance increases by two.\mdpg{209}
Pairwise detector correlations \mdfakespace{}$p_{ij}$\mdfakespace{}~\cite{chen2021} show no unexpected structure (Fig.~3d).\mdpg{210}
The model predicts \mdfakespace{}$\mathrm{LER} = {6.1(7)\times 10^{-7}}$\mdfakespace{} at \mdfakespace{}$d = 9$\mdfakespace{} and \mdfakespace{}$\Lambda = 11.64(15)$, still showing reasonable LER agreement four orders of magnitude below the quantum codes.\mdpg{211}

\pdfbookmark[0]{Heralding leakage}{mdbookmark.213}
\section*{Heralding leakage}

Leakage detection, rather than silent removal, can further improve error correction by converting leakage into heralded, erasure-like errors at known locations~\cite{ma2023,chou2024,chow2024}.\mdpg{216}
The detecting reset-if-leaked sequence, already used in the surface-code demonstration, is a variant of RIL that also flips the ancilla state if and only if the data qubit was leaked (Fig.~3e,f).\mdpg{217}
This ``DRIL bit'', once measured, heralds data-qubit leakage; since the sequence ideally resets the leaked qubit to \mdfakespace{}$\ket{1}$, the decoder can treat the event as an erasure.\mdpg{218}
A distance\nobreakdash-$d$\mdfakespace{} code should reliably correct \mdfakespace{}$d-1$\mdfakespace{} erasures but only \mdfakespace{}$(d-1)/2$\mdfakespace{} unlocated errors, so using heralds in decoding can improve the logical error rate.\mdpg{219}
This opportunity is amplified for exchange-only qubits, given that leakage dominates the error of some operations, as noted above.\mdpg{220}
The erasure is not exact, however: a herald does not reveal when within the round the leak occurred, and errors in the DRIL and its measurement can produce false or missed heralds.\mdpg{221}
Accordingly, the decoder uses heralds to raise the likelihood of leakage on the indicated qubit, rather than treating them as definitive (Methods).\mdpg{222}

Herald retrieval requires additional SWAPs and measurements, whose errors may offset the decoding benefit.\mdpg{225}
We quantify this trade-off with a repetition-code circuit that adds the routing and measurement needed to retrieve the DRIL bits, and decode its data both with and without them.\mdpg{226}
When the heralds are ignored, the added operations lower \mdfakespace{}$\Lambda$\mdfakespace{} from 9.48(11) for the original circuit to 9.11(9).\mdpg{227}
When they are used to decode the same data, \mdfakespace{}$\Lambda$\mdfakespace{} rises to 11.95(11), and the LER reaches \mdfakespace{}${8.7(1.3)\times 10^{-7}}$\mdfakespace{} at \mdfakespace{}$d = 9$\mdfakespace{} (simulated value \mdfakespace{}${4.7(7)\times 10^{-7}}$), a roughly twofold improvement over the original circuit (Fig.~3c).\mdpg{228}
For the repetition code, the herald information more than compensates for the added circuit depth, and the higher \mdfakespace{}$\Lambda$\mdfakespace{} indicates that the advantage grows with code distance.\mdpg{229}
Each experiment of \mdfakespace{}$n_{\mathrm{rounds}}$\mdfakespace{} rounds is repeated \mdfakespace{}$3\times10^6/n_{\mathrm{rounds}}$\mdfakespace{} times; at \mdfakespace{}$d = 9$\mdfakespace{} with heralds, we find a median of only two logical failures per round count, limiting the precision of the \mdfakespace{}$d = 9$\mdfakespace{} LER.\mdpg{230}
\begin{figure}[tbp]
{\centering\includegraphics[width=\columnwidth,height=0.6\textheight,keepaspectratio]{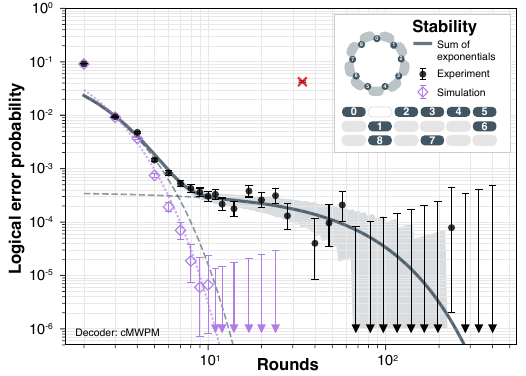}\par}
\par\smallskip
\mdcaptionstyle
\mdcaptiontitle{\textbf{\mdcapit{Fig.~4 \textbar{} Stability measurements.}}}
\mdcapit{Logical error probability for a nine-data-qubit stability experiment versus the number of syndrome-extraction rounds.}
\mdcapit{Black circles depict experimental results and open purple diamonds show predictions from the event-based model; both are decoded with cMWPM using the leakage-aware detector error model (DEM).}
\mdcapit{The error bars are Clopper–Pearson 95\% confidence intervals.}
\mdcapit{Triangles placed at the plot floor denote zero observed failures, but because of finite shot statistics, a range of nonzero LEPs is still within the confidence bounds.}
\mdcapit{For each sequence length (number of rounds of syndrome extraction) we fix the product of the number of rounds and the number of repetitions at \mdfakespace{}\ensuremath{3\times 10^{6}}.}
\mdcapit{The dotted purple curve is an exponential fit of the simulation and the solid gray curve is a likelihood fit of the experiment to a phenomenological sum-of-exponentials.}
\mdcapit{Fit components are shown in dashes and shading indicates the 95\% prediction interval.}
\mdcapit{Fit values are found in Supplementary Table~\mdreftab{logical_error_rates}.}
\mdcapit{The lowest-round point and cross-marked outlier are excluded from the fit, the latter because of a transient readout failure detected in histogram analysis.}
\mdcapit{The stabilizer diagram and data-qubit home locations are shown in the inset.}
\par
\end{figure}
For that dataset, we see a potential indication of \mdfakespace{}$\Lambda_{(d-2)/d}$\mdfakespace{} softening between distances 7 and 9 (Fig.~3c), though that finding depends on low statistics.\mdpg{231}

\pdfbookmark[0]{Stability and rare events}{mdbookmark.249}
\section*{Stability and rare events}
The stability experiment, the spacetime dual of a memory experiment~\cite{gidney2022}, offers a complementary probe of the rare-error regime.\mdpg{250}
Whereas repetition-code memories are most sensitive to (potentially short-lived) errors correlated across many qubits (space), stability experiments are most sensitive to errors correlated across many rounds (time), even if spatially localized.\mdpg{251}
A memory's logical error should fall as qubits are added only when large spatially correlated errors are absent.\mdpg{252}
In contrast, a stability experiment's logical error should decrease with each additional round of syndrome extraction, unless errors persist in time.\mdpg{253}
The stability experiment uses one additional parity check compared to the repetition code, changing the topology of the syndrome extraction from a chain into a ring and enforcing a fixed global parity (Extended Data~Fig.~\mdreffig{figstab}).\mdpg{254}
A logical error occurs when the decoder infers the value of this parity incorrectly.\mdpg{255}

We find that the stability experiment's logical error probability initially decreases rapidly, consistent with simulation, but then plateaus before dropping again (Fig.~4).\mdpg{259}
Present statistics do not constrain the shape of this unexpected error, but we plot a phenomenological sum-of-exponentials fit as a visual guide~\cite{eickbusch2026}.\mdpg{260}
Inspecting the syndrome data, we find that logical errors coincide with events of locally elevated detection probability that persist for many rounds of syndrome extraction (Supplementary Information).\mdpg{261}
For this device and tune-up, an event begins roughly once every 150,000 rounds of syndrome extraction (a probability of \mdfakespace{}$6.6(8) \times 10^{-6}$\mdfakespace{} per round).\mdpg{262}
These events sample three spatially distinct distributions and are consistent with transient occupation of metastable charge configurations~\cite{biesinger2015}.\mdpg{263}
The distributions are localized enough that most events do not cause a memory error.\mdpg{264}
We expect these events will be suppressed in future processors with improved electrostatic design.\mdpg{265}

\pdfbookmark[0]{Projection to larger codes}{mdbookmark.269}
\mdshrinksection*{Projection to larger codes}
The logical error rates needed for large-scale computation will require higher-distance codes than this device supports.\mdpg{270}
We assess larger rotated surface codes using the same event-based model we compared with the experiments above, assuming the present three-rail geometry is extended along its long axis.\mdpg{271}
This model excludes these charge-reconfiguration events, which we do not expect to contribute at current error rates.\mdpg{272}
We find \mdfakespace{}$\Lambda_{\mathrm{surface},(d-2)/d}$\mdfakespace{} is between 0.89 and 0.97 through \mdfakespace{}$d = 9$\mdfakespace{} on a defect-free array (Methods, Extended Data~Fig.~\mdreffig{proj_larger_codes}), just short of the \mdfakespace{}$\Lambda > 1$\mdfakespace{} needed for error suppression.\mdpg{273}
At higher distances, \mdfakespace{}$\Lambda$\mdfakespace{} for 2D topological codes will fall, as SWAP and DD errors grow faster than the protection added by increasing distance; this will generically be true for any nonzero movement error (Methods).\mdpg{274}
Asymptotic suppression is not required, though, since a target LER need only be reached at a finite distance.\mdpg{275}
Some codes also retain a threshold with quasi\nobreakdash-1D connectivity~\cite{gottesman2000}, suggesting that codes tailored to this geometry, potentially building on high-rate constructions~\cite{bravyi2024,breuckmann2021,chow2026a,tang2026,chadwick2026,siegel2026b}, could avoid this limit.\mdpg{276}
We see the SWAP-based ability to adapt to such future codes as a key benefit for the long-term scaling of exchange-only qubits.\mdpg{277}

\pdfbookmark[0]{Implications of flexible QEC in silicon}{mdbookmark.280}
\mdshrinksection*{Implications of flexible QEC in silicon}
Our results show that exchange-only spin qubits in a quasi-one-dimensional geometry can support multiple quantum error-correcting codes by treating connectivity as a software-reconfigurable resource.\mdpg{281}
Leakage can be effectively removed, keeping detectors stable over 1,000 rounds of syndrome extraction, and also detected and converted into erasure information to improve decoding.\mdpg{282}
Our locally parameterized error model predicts quantum-code and repetition-code logical error rates comparable to those measured, the latter below one error per million rounds.\mdpg{283}
Stability experiments reveal a spatially localized but temporally correlated error mechanism, likely related to charge reconfigurations, that the local model does not capture.\mdpg{284}

We expect future large-scale exchange-only system designs to leverage the data movement strategies shown here.\mdpg{286}
SWAP-based connectivity enables the development of codes and syndrome-extraction schedules that suit quasi-one-dimensional hardware, potentially including high-rate constructions.\mdpg{287}
Further progress will require component-level improvements (including higher isotopic purity, faster state preparation and measurement, and increasingly performant control hardware) as well as continued co-design among device geometry, circuit schedules, and codes.\mdpg{288}
We believe exchange-only qubits in silicon offer a compelling combination of manufacturability and flexibility that prepares them for the complexity and connectivity demands of large-scale fault tolerance.\mdpg{289}

\pdfbookmark[0]{References}{mdbookmark.refs}

\pdfbookmark[0]{Methods}{mdbookmark.292}
\section*{Methods}
We first describe the qubit encoding conventions and the operations and circuits executed on the device, then how operation errors are characterized and used to parameterize a single event-based simulation model, and finally how simulated logical errors are attributed to error sources and how syndrome data are decoded.\mdpg{293}
Circuit diagrams are shown in Extended Data; detailed characterization protocols and supporting figures are given in the Supplementary Information.\mdpg{294}

\pdfbookmark[1]{Encoded qubit conventions}{mdbookmark.296}
\subsection*{Encoded qubit conventions}
A linear three-spin DFS qubit can be defined on a chain of three spins in either of two orientations.\mdpg{297}
The three linear spins are denoted `z', `t', and `n', with `t' in the center; the two horizontal orientations are therefore indicated `ztn' or `ntz'.\mdpg{298}
Exchange between spins `z' and `t' defines the \mdfakespace{}$Z$\mdfakespace{} exchange axis, and exchange between `t' and `n' defines the axis \mdfakespace{}$N=Z\cos\phi+X\sin\phi$, where \mdfakespace{}$\phi=2\pi/3$.\mdpg{299}
For either orientation, the qubit is always defined as the total angular momentum of spins `z' and `t', \mdfakespace{}$S_{\mathrm{zt}}$; the remaining spin degree of freedom, the spin-projection quantum number, carries no encoded information and so is called a gauge.\mdpg{300}
When \mdfakespace{}$S_{\mathrm{zt}}=0$, these two spins are in their singlet state, treated as encoded \mdfakespace{}$\ket{0}$.\mdpg{301}
When \mdfakespace{}$S_{\mathrm{zt}}=1$, the three triplet projections are entangled with the n-spin, either in the \mdfakespace{}$S_{\mathrm{ztn}}=1/2$\mdfakespace{} state, which is the encoded \mdfakespace{}$\ket{1}$\mdfakespace{} state, or in the \mdfakespace{}$S_{\mathrm{ztn}}=3/2$\mdfakespace{} state, called \mdfakespace{}$\ket{Q}$, as it is a gauge quadruplet.\mdpg{302}
The encoded states are gauge doublets.\mdpg{303}
In all cases, gauge is neither initialized nor measured.\mdpg{304}
Pulse sequences are designed to operate on the \mdfakespace{}$S_{\mathrm{zt}}$\mdfakespace{} quantum number as a qubit for each triple dot, independent of gauge.\mdpg{305}
RIL gates convert \mdfakespace{}$S_{\mathrm{ztn}}$\mdfakespace{} from 3/2 to 1/2, consuming an ancilla pair of spins initialized as singlet, while leaving \mdfakespace{}$S_{\mathrm{ztn}}=1/2$\mdfakespace{} states untouched; for the DRIL, this singlet converts to triplet only when \mdfakespace{}$S_{\mathrm{ztn}}$\mdfakespace{} is reduced.\mdpg{306}
For the three-spin DFS, single-spin errors cause a combination of leakage (i.e.\@ \mdfakespace{}$\Delta S_{\mathrm{ztn}}=1$) and encoded (i.e.\@ \mdfakespace{}$\Delta S_{\mathrm{ztn}}=0$) error; treated as a quantum-error-correcting inner code, the three-spin DFS is therefore distance 1, justifying the description of spin errors as leakage rather than logical error.\mdpg{307}
The four-spin DFS, not used here, has \mdfakespace{}$\Delta S=1$\mdfakespace{} for any single-spin error, enabling detection of single-spin errors~\cite{bacon2000}, but reset of the total angular momentum would still be needed for this encoding, and reset sequences would be more complicated than in the three-spin case we employ.\mdpg{308}

In this work, we consistently encoded triple-dot DFS qubits such that the lower-left qubit is in `ztn' orientation, all vertical columns of qubits share the same orientation, and the orientations alternate between `ztn' and `ntz' horizontally.\mdpg{310}
The joint orientation of the lower-left qubit and its horizontal neighbor is then `ztnntz', where the `n' spins of both qubits share an interacting exchange axis.\mdpg{311}
The connectivity of the array implies that all neighboring qubit pairs are either in this joint orientation or in `ntzztn', meaning that entangling and RIL gates each require two (very similar) exchange sequences.\mdpg{312}
As noted in the main text, the entangling gates propagate errors from leaked ancillae differently depending on layout: for the pair of CNOT gates used in this work, a leaked ancilla qubit applies a Pauli \mdfakespace{}$Z$\mdfakespace{} to the data qubit in the `ntzztn' layout, but no error in the `ztnntz' layout.\mdpg{313}
Our SWAP construction works for either configuration.\mdpg{314}
We allow the compiler to optimize over several degrees of freedom, namely time-inversion and certain ordering permutations.\mdpg{315}

\pdfbookmark[1]{Operation durations}{mdbookmark.317}
\subsection*{Operation durations}
Exchange sequences are all executed on a 5~ns clock, using pulses whose widths, of order 2~ns, parameterize each exchange evolution angle; Extended Data~Table~\mdreftab{durations}a lists the pulse count and duration of each operation.\mdpg{318}
DD (applied during all operations) uses various multiples of 6 pulses~\cite{sun2024}.\mdpg{319}
The Hadamard gates are substantially slower than their pulse count might suggest due to a limitation of how we currently schedule DD.\mdpg{320}

\pdfbookmark[1]{Circuit durations}{mdbookmark.323}
\subsection*{Circuit durations}
These operations are compiled into the syndrome-extraction circuits of Extended Data~Figs.~\mdreffig{fig913surf}–\mdreffig{figstab}.\mdpg{324}
Extended Data~Table~\mdreftab{durations}b gives the duration of one round of syndrome extraction (SE) for each circuit and the number of experimental repetitions.\mdpg{325}
For the quantum codes we repeat each experiment 50,000 times for each length (number of rounds of syndrome extraction).\mdpg{326}
For the repetition codes and stability experiments we fix the product of the number of syndrome-extraction rounds and the number of experimental repetitions.\mdpg{327}

\pdfbookmark[1]{Operation fidelities}{mdbookmark.330}
\subsection*{Operation fidelities}
Our models require operation fidelity estimates for CNOT, SWAP, leakage reduction, SPAM, and memory errors across the device (Extended Data~Fig.~\mdreffig{op_errors_microscopic}a).\mdpg{331}
Most of these are characterized by randomized benchmarking under conditions intended to better mimic circuit execution and summarized as described in the next section.\mdpg{332}
Mean SWAP and CNOT errors in this device are \mdfakespace{}${6\times 10^{-4}}$\mdfakespace{} and \mdfakespace{}${1.6\times 10^{-3}}$, respectively, the latter roughly threefold lower than in our previous work~\cite{abraham2026}.\mdpg{333}
We compare the means of these distributions to predictions generated from independently characterized microscopic noise sources (Extended Data~Fig.~\mdreffig{op_errors_microscopic}b); measurement techniques and observed distributions can be found in the Supplementary Information.\mdpg{334}
To leading order in these small errors, we treat the error terms as additive, allowing us to quote independent error contributions from each microscopic source.\mdpg{335}
We find that gate operations, including SWAP, are principally limited by memoryless noise (Supplementary Information) and coherent exchange error, both of which we expect to be reduced in future controller revisions.\mdpg{336}
DD errors during SPAM are largely limited by magnetic noise, which motivates both faster operations and further isotopic enrichment.\mdpg{337}
We expect additional error reduction from better-optimized exchange sequences.\mdpg{338}

\pdfbookmark[1]{BIRB summarization methodology used in Extended Data~Fig.~\mdreffig{op_errors_microscopic}}{mdbookmark.341}
\subsection*{BIRB summarization methodology used in Extended Data~Fig.~\mdreffig{op_errors_microscopic}}
Although interleaved randomized benchmarking (IRB) and its variations can exhibit systematic error in the presence of coherent and contextual noise~\cite{carignandugas2019}, we use them here as a metric for individual operation performance on our quantum processing unit (QPU).\mdpg{342}
For the blind interleaved randomized benchmarking (BIRB)~\cite{weinstein2023} results in Extended Data~Fig.~\mdreffig{op_errors_microscopic}, we compare the error rates of sequences of random Cliffords~\cite{andrews2019} to ones with the operation of interest interleaved between each Clifford.\mdpg{343}
For unitary two-qubit operations (CNOT, SWAP) and DD during initialization and measurement, the interleave consisted of that gate along with DD on all other qubits on the device.\mdpg{344}
This additional activity provides a more realistic context for the gate performance during the actual circuit.\mdpg{345}

All other gates ((D)RILs and DD-during-SWAP, -RIL, and -CNOT) were interleaved along with the full parallel context of their appearances in the circuits studied.\mdpg{347}
Note that in most cases, multiple distinct contexts were available for the same gate due to the various ways parallel operations occur in different circuits.\mdpg{348}
A BIRB result was obtained for each context.\mdpg{349}
Because BIRB analysis is less stable for these low-error (or, for (D)RILs, non-unitary) operations, we fit the reference and interleaved data jointly rather than fitting each separately and subtracting.\mdpg{350}
This joint fit utilizes a three-state (0/1/leaked) effective transition matrix for both the reference Cliffords and the interleaved operation, allowing us to ensure well-bounded and positive errors for all channels.\mdpg{351}
If one result within a set has a fit uncertainty at least five times smaller than the next best, we take it as the representative for the gate in \textit{all} contexts.\mdpg{352}
Otherwise, we use the mean of all values in the set, with a summed variance.\mdpg{353}

\pdfbookmark[1]{Simulation model}{mdbookmark.356}
\subsection*{Simulation model}
We simulate the three quantum codes, the repetition code, and the stability experiment with a single event-based error model constrained by the measured error distributions of the local operations described above.\mdpg{357}
``Event-based model'' refers to a model in which more detailed, microscopic phenomena are coarse-grained into Pauli and leakage error events accompanying gate sequences, as we now elaborate.\mdpg{358}

The errors resulting from BIRB are used directly to set the overall scale of each error channel, with initialization and measurement errors taken from assignment fidelity (Supplementary Sec.~\mdrefsec{Operation error attribution}).\mdpg{360}
For the (D)RIL gadgets, whose BIRB also includes the ancilla's initialization and routing, we first subtract those errors, which the simulation applies separately (Supplementary Information).\mdpg{361}
How each error is distributed over Pauli operators is set by full-spin simulations of gates under the characterized microscopic noise sources, including miscalibration measured by purity benchmarking (Supplementary Information).\mdpg{362}
The relative Pauli weights are extracted from these simulations by averaging over the gauge degree of freedom, employing the Gauge-Averaged QuQuart map (GAQQMap) described in ref.~\cite{abraham2026}, Supplementary Section~S4.\mdpg{363}
Together, the measured errors and these Pauli weights set the probabilities of Pauli and leakage error events.\mdpg{364}

We apply these channels of error events to each circuit and sample shots with a leakage-aware stabilizer tableau simulator~\cite{aaronson2004}.\mdpg{366}
Because leakage can change the Clifford action of a gate by more than a Pauli, we simulate each shot with its own tableau rather than tracking Pauli frames relative to a single noiseless reference.\mdpg{367}
For example, when both qubits are encoded, our CNOT in the `ntzztn' orientation acts as \mdfakespace{}$\mathrm{CNOT}_{\mathrm{c}\to\mathrm{t}}$, but when its target is leaked it acts only as \mdfakespace{}$Z_{\mathrm{c}}$\mdfakespace{} on the control; these differ by \mdfakespace{}$Z_{\mathrm{c}}\,\mathrm{CNOT}_{\mathrm{c}\to\mathrm{t}}$, which is not a Pauli.\mdpg{368}
In the simulator, each gate is specified by its Clifford action for every combination of encoded and leaked operands, leaked qubits are tracked alongside the tableau, and stochastic Pauli and leakage error channels can both leak qubits and return them to the encoded space (seepage).\mdpg{369}
This pipeline coarse-grains non-Markovian spin-level dynamics into stationary qubit-level error processes that scale to simulations of large systems.\mdpg{370}
Whether this kind of simplification retains sufficient accuracy to predict QEC performance is a critical question as we design and build increasingly large machines.\mdpg{371}

\pdfbookmark[1]{Error attribution}{mdbookmark.373}
\subsection*{Error attribution}
We allocate the modeled logical error rate of each code among its set \mdfakespace{}$N$\mdfakespace{} of \mdfakespace{}$n$\mdfakespace{} operation error sources using Shapley values~\cite{shapley1953} (Fig.~2c).\mdpg{374}
For each subset \mdfakespace{}$S\subseteq N$, we simulate \mdfakespace{}$\mathrm{LER}(S)$\mdfakespace{} with the sources in \mdfakespace{}$S$\mdfakespace{} at their nominal strengths and all others switched off, decoding every subset with the DEM of the full model.\mdpg{375}
If the sources are switched on one at a time, source \mdfakespace{}$i$\mdfakespace{} raises the LER by \mdfakespace{}$\mathrm{LER}(S\cup\{i\})-\mathrm{LER}(S)$, where \mdfakespace{}$S$\mdfakespace{} is the set already on; this increase depends on the order.\mdpg{376}
Its Shapley value \mdfakespace{}$\phi_i$\mdfakespace{} is this increase averaged over all \mdfakespace{}$n!$\mdfakespace{} orders,\mdpg{377}
\[\phi_i=\sum_{S\subseteq N\setminus\{i\}}\frac{|S|!\,(n-|S|-1)!}{n!}\left[\mathrm{LER}(S\cup\{i\})-\mathrm{LER}(S)\right],\mdspaceson\]
where the weight is the fraction of orders in which exactly the sources in \mdfakespace{}$S$\mdfakespace{} precede \mdfakespace{}$i$.\mdpg{380}
A logical failure that requires errors from two sources at once is thereby split between those sources, without assuming any particular dependence of the LER on the error rates.\mdpg{381}
Because the noiseless circuit has zero LER, the contributions sum to the full modeled LER, \mdfakespace{}$\sum_i\phi_i=\mathrm{LER}(N)-\mathrm{LER}(\varnothing)=\mathrm{LER}(N)$.\mdpg{382}
We note that similar sensitivity-based attributions, such as those in~\cite{chen2021,acharya2023,acharya2025}, help assess performance changes under small adjustments to error rates near the chosen operating point.\mdpg{383}
We use Shapley values to allocate the full modeled LER, including joint contributions, recovering the corresponding sensitivity-based attribution when the LER depends linearly on the error rates.\mdpg{384}
For the microscopic attribution (Fig.~2d), we allocate each \mdfakespace{}$\phi_i$\mdfakespace{} in proportion to its source's modeled error attribution (Extended Data~Fig.~\mdreffig{op_errors_microscopic}b): with \mdfakespace{}$p_{im}$\mdfakespace{} the contribution of mechanism \mdfakespace{}$m$\mdfakespace{} to source \mdfakespace{}$i$\mdfakespace{} and \mdfakespace{}$p_i=\sum_m p_{im}$, mechanism \mdfakespace{}$m$\mdfakespace{} receives \mdfakespace{}$\psi_m=\sum_i (p_{im}/p_i)\,\phi_i$.\mdpg{385}

\pdfbookmark[1]{Leakage-aware decoding}{mdbookmark.388}
\subsection*{Leakage-aware decoding}
Whereas our simulations sample complete shots, decoding requires a compact description of how each error affects the measured detectors: a detector error model (DEM), which lists independent error mechanisms, each with its probability and the detectors and logical observables it flips.\mdpg{389}
We derive the DEMs from the same event-based model and decode the syndrome data of our experiments and of their simulations identically with them; simulations of larger codes are decoded as described in the section `Projection to larger codes'.\mdpg{390}
As in the standard construction~\cite{gidney2021}, each error event is propagated through the circuit on its own relative to the noiseless circuit, here tracking, for each qubit, its Pauli frame ($I$, \mdfakespace{}$X$, \mdfakespace{}$Y$, or \mdfakespace{}$Z$) and whether it is leaked.\mdpg{391}
Since a Pauli frame cannot follow the full action of leaked qubits, probabilistic rules approximate how they interact with entangling sequences, (D)RIL gadgets, and readout.\mdpg{392}
A single leakage event can therefore produce several distinct error mechanisms, including hyperedges that flip more than two detectors.\mdpg{393}
Measured DRIL bits enter the DEM as additional herald detectors.\mdpg{394}
The construction is detailed in the Supplementary Information.\mdpg{395}

We decode each DEM with two offline decoders.\mdpg{397}
The first, \texttt{\mdfakespace{}tesseract}, searches for the most likely set of error mechanisms directly on the hypergraph, using the herald detectors like any other.\mdpg{398}
The second, correlated minimum-weight perfect matching (cMWPM), as implemented in \texttt{\mdfakespace{}PyMatching}~\cite{higgott2025}, requires every error mechanism to flip at most two detectors, so we split each hyperedge into one- and two-detector pieces that already appear as error mechanisms of the DEM, such that the pieces' logical flips combine to those of the hyperedge.\mdpg{399}
It also cannot use the heralds as detectors; instead, we remove them and condition each shot's matching graph on the heralds that fired.\mdpg{400}
An error mechanism whose heralds all fired is included with probability \mdfakespace{}$p/P_{\mathrm{h}}$, the probability that it caused its herald, where \mdfakespace{}$P_{\mathrm{h}}$\mdfakespace{} is the total probability of all error mechanisms that fire that herald (for mechanisms that fire several heralds, we use the first), capped at 1/2; at the cap the edge has zero weight, as for an erasure.\mdpg{401}
An error mechanism whose heralds did not all fire is excluded.\mdpg{402}

\pdfbookmark[1]{Logical error rate fits and uncertainties}{mdbookmark.404}
\subsection*{Logical error rate fits and uncertainties}
We model the logical error probability after \mdfakespace{}$n_{\mathrm{rounds}}$\mdfakespace{} rounds of syndrome extraction as\mdpg{405}
\[\mathrm{LEP}(n_{\mathrm{rounds}})=\tfrac{1}{2}\left[1-(1-2\,\mathrm{LER})^{n_{\mathrm{rounds}}}\right],\mdspaceson\]
where \mdfakespace{}$\mathrm{LER}$\mdfakespace{} is the logical error rate per round.\mdpg{408}
For each code, basis and decoder, we fit \mdfakespace{}$\mathrm{LER}$\mdfakespace{} by maximum likelihood, treating the number of logical failures at each \mdfakespace{}$n_{\mathrm{rounds}}$\mdfakespace{} as a binomial count with failure probability \mdfakespace{}$\mathrm{LEP}(n_{\mathrm{rounds}})$\mdfakespace{} over the repetitions taken at that \mdfakespace{}$n_{\mathrm{rounds}}$.\mdpg{409}
For the repetition code, we fit the suppression factor \mdfakespace{}$\Lambda$\mdfakespace{} in the same way to the failure counts of all subsets and all values of \mdfakespace{}$n_{\mathrm{rounds}}$\mdfakespace{} at once, taking \mdfakespace{}$\mathrm{LER}(d)=C\Lambda^{-(d+1)/2}$\mdfakespace{} for the subset of distance \mdfakespace{}$d$.\mdpg{410}
We estimate uncertainties by bootstrapping over \mdfakespace{}$n_{\mathrm{rounds}}$: we draw the measured round-count values at random with replacement, refit using only the data at the drawn values, and take the standard deviation of the refitted values over 2,000 draws.\mdpg{411}
For \mdfakespace{}$\Lambda$, each drawn \mdfakespace{}$n_{\mathrm{rounds}}$\mdfakespace{} brings the data of all subsets at that round count, because the subsets are taken from the same distance\nobreakdash-9 repetitions and are not independent.\mdpg{412}
Quoted uncertainties are \mdfakespace{}$\pm 1\sigma$; the uncertainty of a basis average combines the \mdfakespace{}$Z$- and \mdfakespace{}$X$-basis uncertainties in quadrature.\mdpg{413}

\pdfbookmark[1]{Projection to larger codes}{mdbookmark.416}
\subsection*{Projection to larger codes}
When simulating larger codes beyond the size of our present device, we assume the same three-rail geometry extended along its long axis (Extended Data~Fig.~\mdreffig{proj_larger_codes}a).  Onto this, we map rotated surface codes of distance \mdfakespace{}$d = 3$\mdfakespace{} to \mdfakespace{}$d = 9$\mdfakespace{} and  simulate syndrome extraction circuits with our event-based model representative of present experiments, with each gate operation being allocated an observed device-mean error rate.\mdpg{417}
Data qubits reside on the front and back rails, and the middle rail primarily forms a path along which ancillae move back and forth by SWAP gates.\mdpg{418}
Each round of stabilizer measurements is split into four waves.  A subset of stabilizers is extracted in parallel by bare syndrome ancillae visiting data qubits in a prescribed order and interacting via CNOT gates.  Hadamard gates at the beginning and end of \mdfakespace{}$X$\mdfakespace{} syndrome waves flip the basis being measured.\mdpg{419}
The round then concludes with leakage removal on every data qubit via a DRIL gate, which requires interaction with a freshly prepared singlet (zero-encoded ancilla).\mdpg{420}
All ancillae (syndrome and DRIL) are initialized and measured in designated locations on the front rail.\mdpg{421}
The path can detour around defective sites by shifting to a neighboring rail, and data qubits are placed in available locations adjacent to the path.\mdpg{422}
Of 24 sampled arrays in which each site is independently defective with probability 5\%, we average over the 23 that can host every distance up to 9.\mdpg{423}

For each array, distance and basis, we simulate memory experiments with \mdfakespace{}$n_{\mathrm{rounds}}=d$\mdfakespace{} and \mdfakespace{}$n_{\mathrm{rounds}}=2d$, using 262,144 shots each, and decode them with cMWPM on a leakage-unaware DEM of the same model.\mdpg{425}
Fired DRIL heralds act as soft erasures: each sets a probability of 0.25 for the set of possible error channels on its data qubit since the last DRIL application.\mdpg{426}
Unlike in the experiments, this DEM is Pauli-only; leakage-aware decoding of larger codes is part of ongoing work (Supplementary~Sec.~\mdrefsec{Leakage-aware DEM construction}).\mdpg{427}
The LER per round is calculated by comparing the results at \mdfakespace{}$n_{\mathrm{rounds}}=d$\mdfakespace{} and \mdfakespace{}$n_{\mathrm{rounds}}=2d$, in order to decouple errors occurring during preparation and readout of the code block.\mdpg{428}
Every simulated circuit has circuit distance \mdfakespace{}$d$.\mdpg{429}

On defect-free arrays, the basis-averaged LER changes little with distance (Extended Data~Fig.~\mdreffig{proj_larger_codes}b), from \mdfakespace{}${2.74\times 10^{-2}}$\mdfakespace{} at \mdfakespace{}$d = 3$\mdfakespace{} to \mdfakespace{}${3.37\times 10^{-2}}$\mdfakespace{} at \mdfakespace{}$d = 9$, so that \mdfakespace{}$\Lambda_{3/5}$, \mdfakespace{}$\Lambda_{5/7}$\mdfakespace{} and \mdfakespace{}$\Lambda_{7/9}$\mdfakespace{} are 0.95(1), 0.97(1) and 0.89(1).\mdpg{431}
For comparison, our simulation of the experimental \mdfakespace{}$d = 3$\mdfakespace{} circuit with the same model, also decoded with cMWPM, gives \mdfakespace{}${1.60\times 10^{-2}}$\mdfakespace{} (Supplementary Table~\mdreftab{logical_error_rates}).\mdpg{432}
The projection differs from that simulation in its device-mean rates and Pauli-only DEM (above), and in its schedules, which are compiled for the whole code family, at any distance and around any defects, rather than hand-optimized for a single device.\mdpg{433}
The round lengthens with distance, from 109 layers of parallel operations at \mdfakespace{}$d = 3$\mdfakespace{} to 162 at \mdfakespace{}$d = 9$, because ancillae travel further back and forth along the path.\mdpg{434}
Data qubits also accumulate more idling error per round at larger distance.\mdpg{435}
Defects lengthen the path, and with it the round, further: at \mdfakespace{}$d = 9$, rounds average 207 layers.\mdpg{436}
Averaged over the 23 sampled arrays, the LER rises from \mdfakespace{}${2.77\times 10^{-2}}$\mdfakespace{} at \mdfakespace{}$d = 3$\mdfakespace{} through \mdfakespace{}${3.29\times 10^{-2}}$\mdfakespace{} and \mdfakespace{}${3.98\times 10^{-2}}$\mdfakespace{} to \mdfakespace{}${5.76\times 10^{-2}}$\mdfakespace{} at \mdfakespace{}$d = 9$, so that \mdfakespace{}$\Lambda_{3/5}$, \mdfakespace{}$\Lambda_{5/7}$\mdfakespace{} and \mdfakespace{}$\Lambda_{7/9}$\mdfakespace{} are 0.84(2), 0.83(3) and 0.69(3).\mdpg{437}
The median over the arrays is within 8\% of the mean at every distance.\mdpg{438}

\pdfbookmark[1]{Methods references}{mdbookmark.methodsrefs}
\begingroup
\renewcommand{\refname}{\mdmethodsrefname}

\endgroup

\mdpg{authors-before}
\clearpage
\onecolumngrid
\pdfbookmark[0]{Authors}{mdbookmark.authors}
\vspace*{\fill}
\noindent\hfill\begin{minipage}{\mdabstractwidth}
\mdpg{authors}
\section*{Authors}
\noindent \textbf{IBM Silicon Spin Qubit Team:} Michael Abraham, Edwin Acuna, Moonmoon Akmal, Carter Andrews, Hussein P. Anton, Katherine M. Beech, Aaron J. Bluestone, Jacob Z. Blumoff\textsuperscript{*}, Matthew G. Borselli, Brydon Boyd, Jacob T. Boyer, Peter D. Brewer, Steven L. Brown, Joseph D. Broz, Steven S. Bui, Tyler A. Cain, John B. Carpenter, Stephen Carr, Brittany E. Carter, Faustin W. Carter, Matthew D. Chambers, James M. Chappell, Kevin C. Chen, Maxwell D. Choi, Matthew N. H. Chow, Justin E. Christensen, Aaron M. Chronister, Andrew M. Clapper, Abigail A. Coker, Michael D. Cornelius, Gregory M. Crosswhite, Garrison M. Crouch, Stanislav Culaclii, Erik S. Daniel, Dominic Daprano, John K. David, Genalyn S. Devera, J. P. Dodson, Charles R. Elliott, Kevin Eng, Colin P. Feeney, David J. Fialkow, Dylan H. Finestone, Micha N. Fireman, Bryan H. Fong, Trevor M. Fowler, Richie Y. Fu, Zachary A. Geiger, Bradley W. Greene, Rafael Guerra Fuentes, Hrayr K. Gurgenian, Alex Hamill, Brooke M. Hardesty, Jim W. Harrington\textsuperscript{*}, Ben M. Harrison, Alex Hirman, Donald A. Hitko, Dominic M. Holloman, Daniel R. Hulbert, Jake M. Hundley, Eric B. Isaacs, Clayton A. C. Jackson, Paul C. Jerger, Barry Johnson, Aaron M. Jones, Michael P. Jura, Adour V. Kabakian, Tyler Keating, Joseph Kerckhoff, Andrey A. Kiselev, Patrick W. Krantz, Thaddeus D. Ladd\textsuperscript{*}, Sanaaya Lakdawala, Elias Lawson-Fox, Alwina R. Liu, Manny R. Macias, Theodore K. Macioce, Ryan M. Martin, Daniel S. Matic, Gavin C. Mazur, Ryan McGeehan, Olivia F. Means, Austin E. Meyer, Ivan Milosavljevic, Samuel Mumford, Tina Niknejad, Rebecca N. Nishide, Travis J. Norton, Andrew Pan, Winston Pouse, Eric M. Prophet, Megan Quach, Matthew D. Reed\textsuperscript{*}, Marcus D. Rentie, Alec T. Roberson, Zechariah Rogers, Golam Sabbir, Spencer A. Sager, Christopher D. Sanborn, Jonathan S. Sanchez, Rachel H. Sarmiento, Christian J. Schnaible, Cole Scott, Shay M. Seguin, Aaron Smith, Daniel E. Smith, James D. Soash, Kevin C. Staley, Andrea F. Su, June Suh, Bo Sun, Christopher M. Swank, Noah Swimmer, Mariano J. Taboada, Bryan J. Thomas, Yessica Torres, Alan Tran, Ivan Tran, Tommy P. Tran, James R. van Meter, Franklin Vartanian, Daniel Volya, Annette L. Wagner, Daniel R. Ward, Aaron J. Weinstein, Abigail L. Wessels, Thomas V. Westrick, Evan T. White, Randall M. White, Parker Williams, Catrina E. Wilson, Courtney P. Wilt, Matthew C. Wingert, Jacob H. Yeh, Clifford S. YoungSciortino, Andrew Ziegler
\par\smallskip\noindent\textsuperscript{*}\mdcorrespondinglabel
\par\smallskip\noindent IBM Research, Malibu, CA, USA.
\end{minipage}
\hfill\null\par
\vspace*{\fill}
\clearpage
\onecolumngrid

\clearpage
\noindent\mdturned{\begin{minipage}{\textheight}
\pdfbookmark[0]{Extended Data}{mdbookmark.441}
\section*{Extended Data}
\par\medskip
\noindent\begin{minipage}{\linewidth}
{\centering\includegraphics[width=\linewidth,height=0.6\textheight,keepaspectratio]{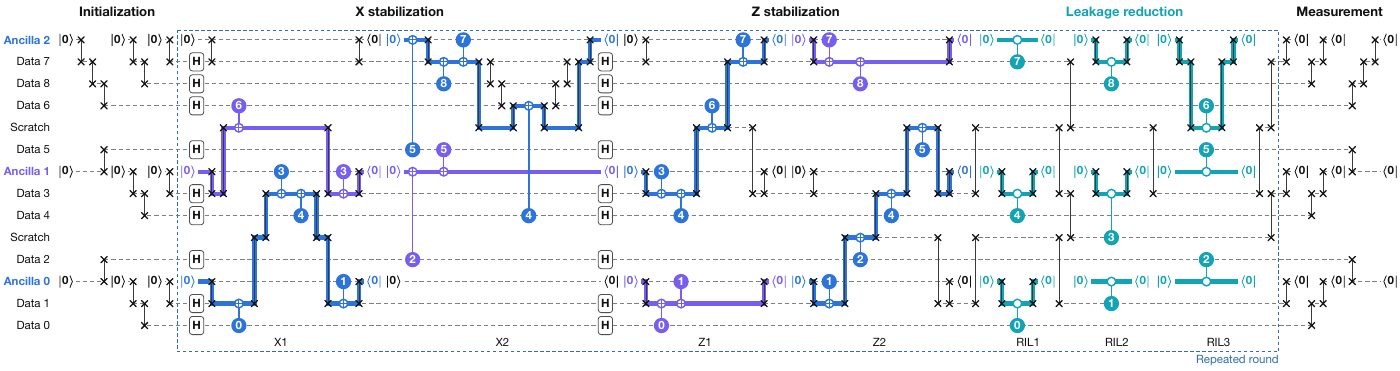}\par}
\par\smallskip
\mdcaptionstyle
\mdcaptiontitle{\textbf{\mdcapit{Extended Data~Fig.~\mdreffig{fig913surf} \textbar{} Surface-code circuit diagram.}}}
\mdcapit{A traditional quantum circuit diagram for the \mdfakespace{}$\mdllb 9,1,3\mdrrb _{\mathrm{surface}}$\mdfakespace{} code implementation.}
\mdcapit{Circuits start with initialization of the data qubits, go through repeated rounds of syndrome extraction and leakage reduction, and end with data-qubit measurement; the waves in the dashed box (``Repeated round'') are repeated \mdfakespace{}$n_{\mathrm{rounds}}$\mdfakespace{} times, with \mdfakespace{}$n_{\mathrm{rounds}}$\mdfakespace{} swept.}
\mdcapit{``$\ket{0}$'' indicates an initialization operation and ``$\bra{0}$'' a measurement.}
\mdcapit{The locations of initialized ancilla qubits are traced out as a function of time, moving vertically along SWAP gates; data-qubit locations are indicated with dashed lines, and uninitialized ``scratch'' qubits are labeled but not traced.}
\mdcapit{When an ancilla interacts with a data qubit via a two-qubit entangling gate, that data qubit is labeled with a colored circle.}
\mdcapit{Data-qubit preparation and measurement here are shown for the \mdfakespace{}$Z$\mdfakespace{} basis only.}
\mdcapit{Depicted is the variant where the detecting RIL ancillae are measured; in the unmeasured variant they are neither swapped back to their starting positions nor measured.}
\par
\end{minipage}
\par\bigskip
\end{minipage}}
\clearpage

\mdedtop
\noindent\begin{minipage}{\linewidth}
{\centering\includegraphics[width=\linewidth,height=0.6\textheight,keepaspectratio]{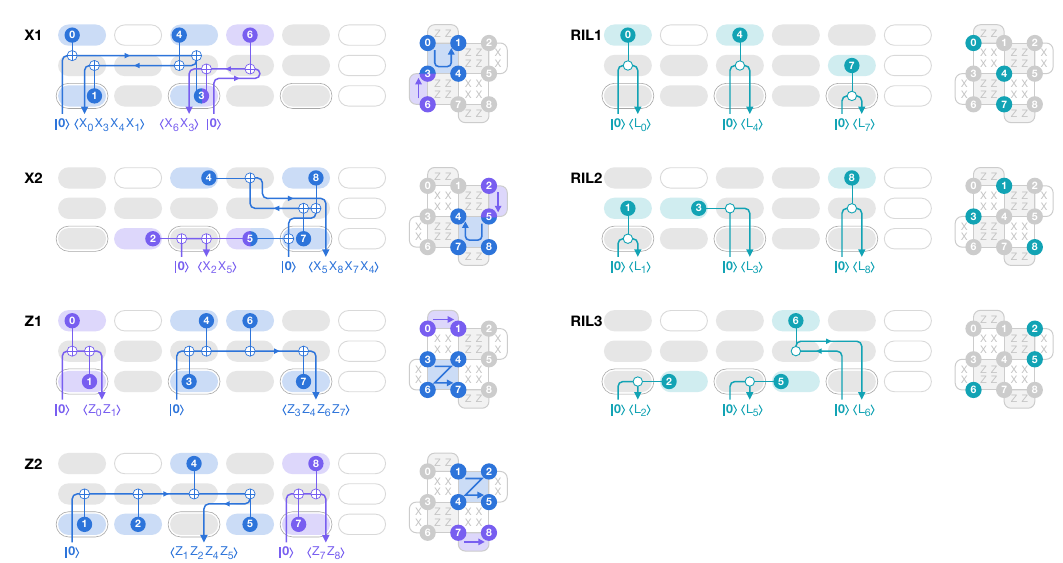}\par}
\par\bigskip
\mdcaptionstyle
\mdcaptiontitle{\textbf{\mdcapit{Extended Data~Fig.~\mdreffig{fig913surftraj} \textbar{} Surface-code interaction and stabilizer diagrams.}}}
\mdcapit{Left: Interaction and stabilizer diagrams for all four waves of syndrome extraction of the \mdfakespace{}$\mdllb 9,1,3\mdrrb _{\mathrm{surface}}$\mdfakespace{} code.}
\mdcapit{Right: Interaction and stabilizer diagrams for all three waves of leakage reduction of the \mdfakespace{}$\mdllb 9,1,3\mdrrb _{\mathrm{surface}}$\mdfakespace{} code.}
\mdcapit{Interaction diagrams trace the route each ancilla takes through the device to interact with the labeled data qubits in each wave; labels of data qubits not involved in that wave's stabilizer measurements are suppressed.}
\mdcapit{Stabilizer diagrams are labeled with arrows that indicate the order in which ancillae interact with data qubits.}
\mdcapit{``$\ket{0}$'' indicates an initialization operation; where an ancilla is measured, its stabilizer is labeled (e.g.\@ \mdfakespace{}$\langle Z_1 Z_2 Z_4 Z_5 \rangle$).}
\mdcapit{Extended Data~Fig.~\mdreffig{figZ2decomp} steps through one of these waves in detail.}
\mdcapit{Depicted is the variant where the detecting RIL ancillae are measured (with DRIL bit values \mdfakespace{}$\langle L_N \rangle$\mdfakespace{} for data qubit \mdfakespace{}$N$); in the unmeasured variant they are neither swapped back to the front rail nor measured.}
\par
\end{minipage}
\mdedbottom

\mdedtop
\noindent\begin{minipage}{\linewidth}
{\centering\includegraphics[width=\linewidth,height=0.88\textheight,keepaspectratio]{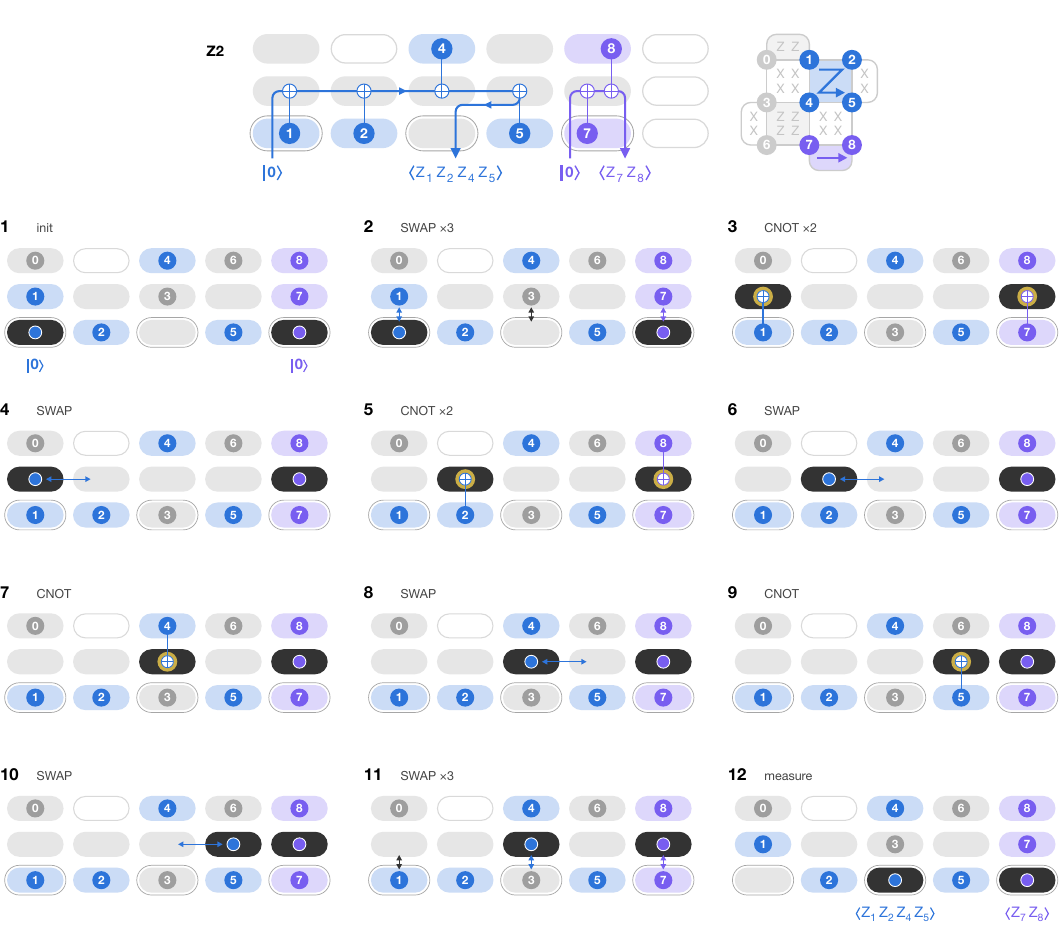}\par}
\par\bigskip
\mdcaptionstyle
\mdcaptiontitle{\textbf{\mdcapit{Extended Data~Fig.~\mdreffig{figZ2decomp} \textbar{} Surface-code Z2 stabilizer sequence details.}}}
\mdcapit{Top left: A circuit interaction trajectory diagram for a single wave of syndrome extraction.}
\mdcapit{Top right: A stabilizer diagram corresponding to that wave.}
\mdcapit{Bottom: The interaction diagram reduced to a series of time steps with applied gates indicated, explicitly showing SWAPs.}
\mdcapit{The location of every qubit is labeled for every time step, with gate operations between qubits drawn.}
\mdcapit{Ancilla qubits are shaded in black and data qubits are blue, purple, or gray depending on whether they are involved in the \mdfakespace{}$\langle Z_1 Z_2 Z_4 Z_5 \rangle$\mdfakespace{} (blue), the \mdfakespace{}$\langle Z_7 Z_8 \rangle$\mdfakespace{} (purple) stabilizer measurement, or neither (gray).}
\mdcapit{Notation as in Extended Data~Figs.~\mdreffig{fig913surf} (circuit diagram) and \mdreffig{fig913surftraj} (interaction and stabilizer diagrams).}
\par
\end{minipage}
\mdedbottom

\clearpage
\noindent\mdturned{\begin{minipage}{\textheight}
\par\medskip
\noindent\begin{minipage}{\linewidth}
{\centering\includegraphics[width=\linewidth,height=0.88\textheight,keepaspectratio]{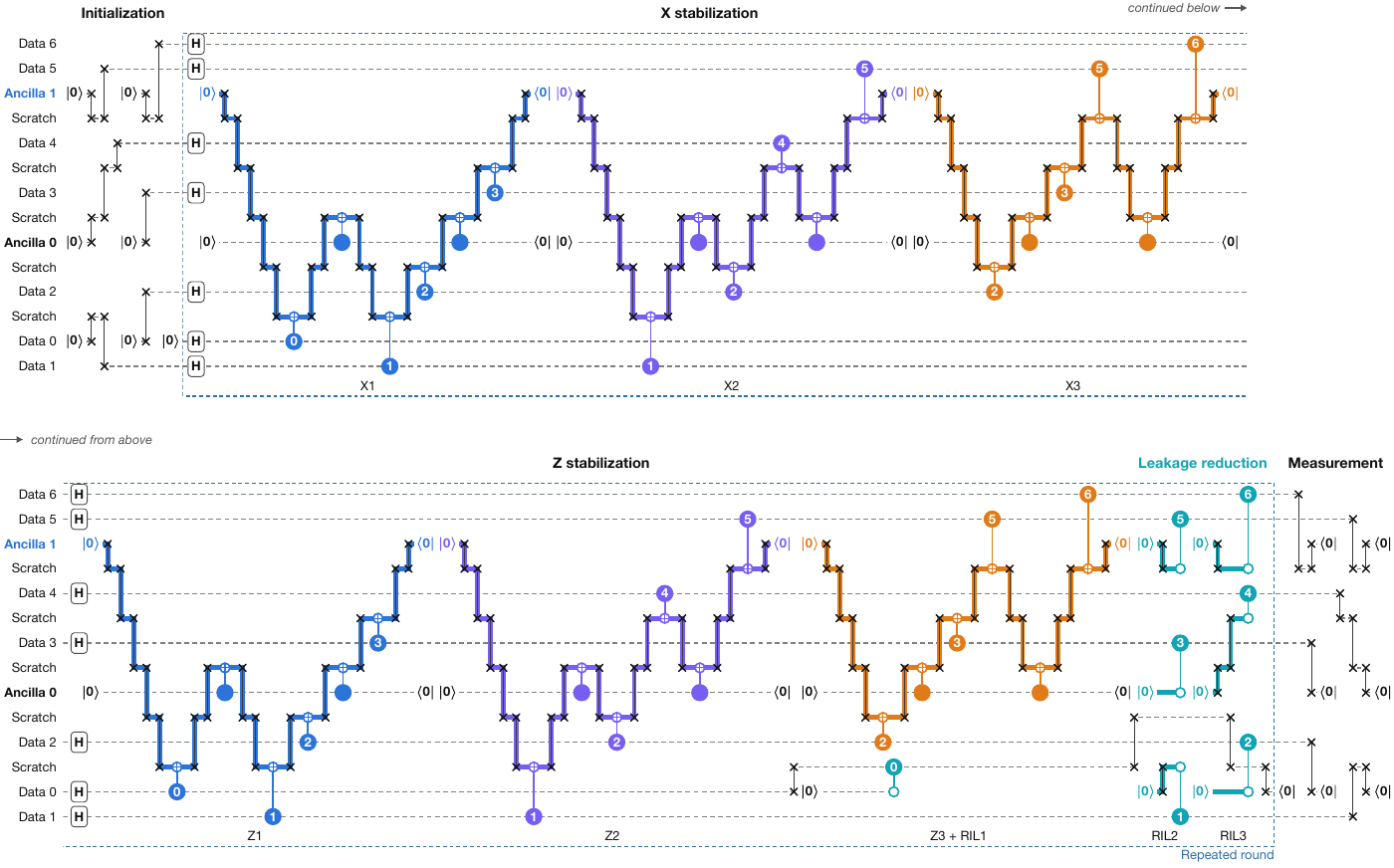}\par}
\par\smallskip
\mdcaptionstyle
\mdcaptiontitle{\textbf{\mdcapit{Extended Data~Fig.~\mdreffig{fig713} \textbar{} Color-code circuit diagram.}}}
\mdcapit{A traditional quantum circuit diagram for the \mdfakespace{}$\mdllb 7,1,3\mdrrb _{\mathrm{color}}$\mdfakespace{} code, split across two rows: top, data initialization and the three \mdfakespace{}$X$-stabilizer waves; bottom, continuing, the three \mdfakespace{}$Z$-stabilizer waves, leakage reduction and data measurement.}
\mdcapit{Here Ancilla 0 is used as a flag qubit.}
\mdcapit{Data-qubit preparation and measurement are shown for the \mdfakespace{}$Z$\mdfakespace{} basis only.}
\mdcapit{The stabilizer and leakage-reduction waves in the dashed box (``Repeated round'') are repeated \mdfakespace{}$n_{\mathrm{rounds}}$\mdfakespace{} times, with \mdfakespace{}$n_{\mathrm{rounds}}$\mdfakespace{} swept.}
\mdcapit{Notation as in Extended Data~Fig.~\mdreffig{fig913surf}.}
\par
\end{minipage}
\par\bigskip
\end{minipage}}
\clearpage

\mdedtop
\noindent\begin{minipage}{\linewidth}
{\centering\includegraphics[width=\linewidth,height=0.6\textheight,keepaspectratio]{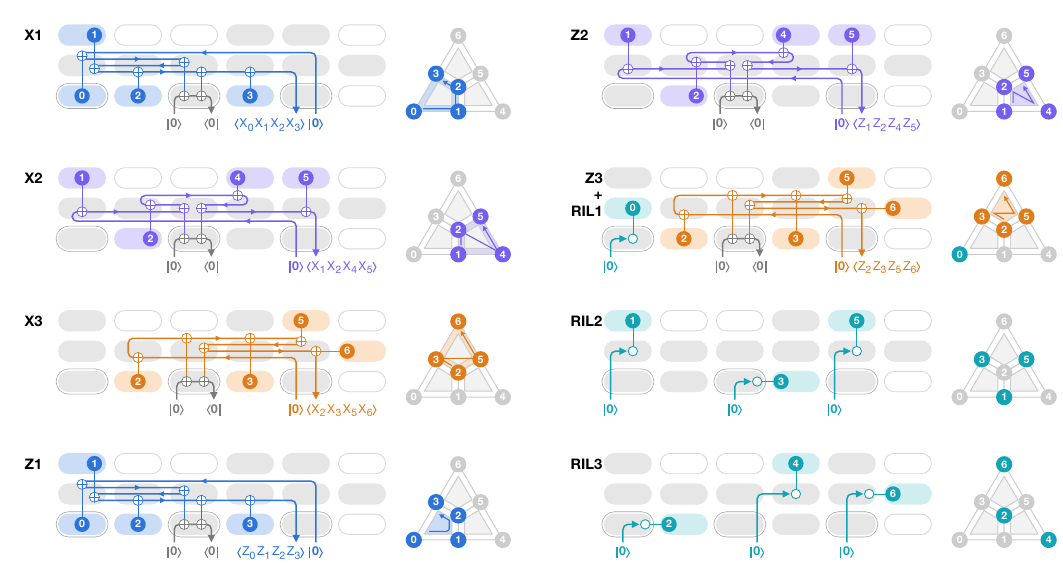}\par}
\par\bigskip
\mdcaptionstyle
\mdcaptiontitle{\textbf{\mdcapit{Extended Data~Fig.~\mdreffig{fig713traj} \textbar{} Color-code interaction and stabilizer diagrams.}}}
\mdcapit{Interaction and stabilizer diagrams for all six waves of syndrome extraction and the three waves of leakage reduction, in time order down the left column and then the right.}
\mdcapit{Here Ancilla 0 (middle of bottom row) is used as a flag qubit.}
\mdcapit{Notation as in Extended Data~Fig.~\mdreffig{fig913surftraj}.}
\par
\end{minipage}
\mdedbottom

\mdedtop
\noindent\begin{minipage}{\linewidth}
{\centering\includegraphics[width=\linewidth,height=0.88\textheight,keepaspectratio]{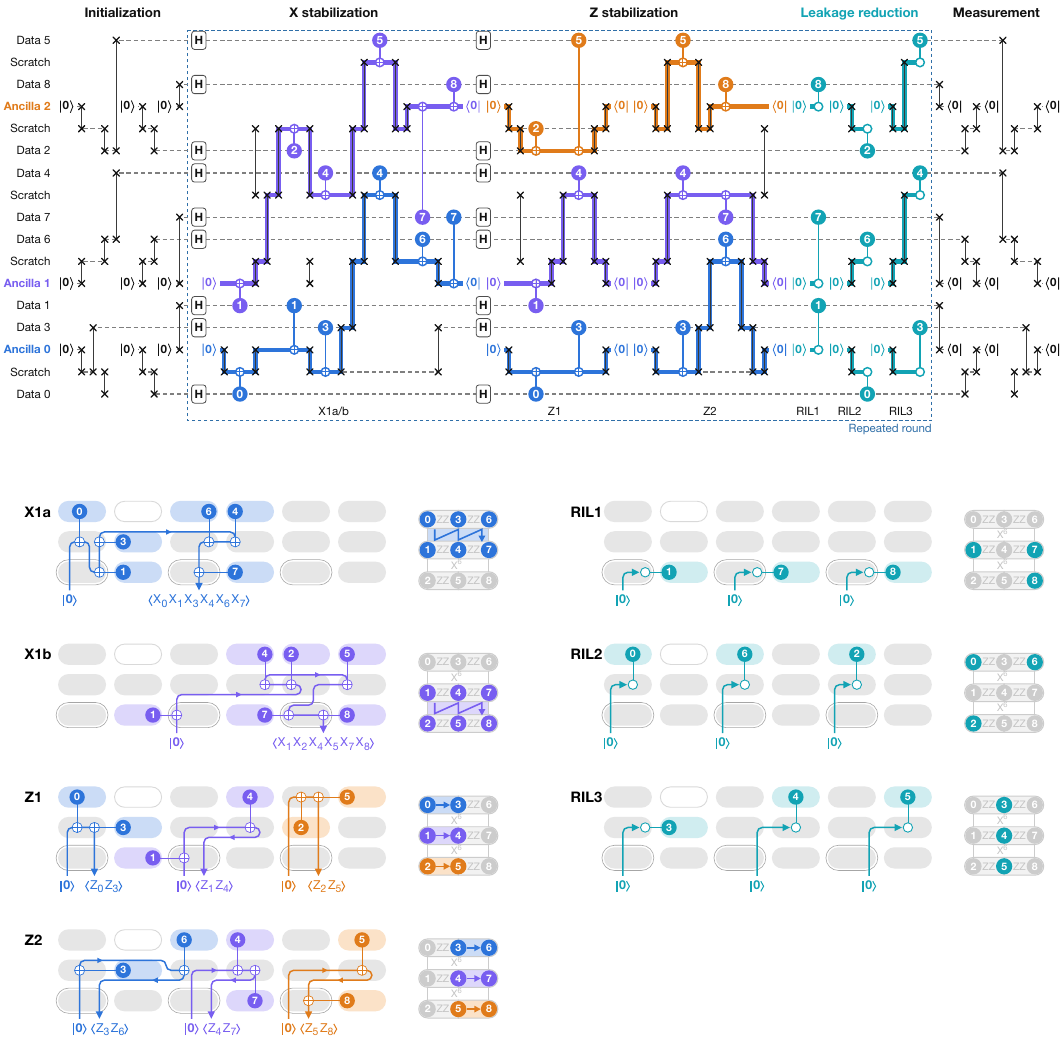}\par}
\par\bigskip
\mdcaptionstyle
\mdcaptiontitle{\textbf{\mdcapit{Extended Data~Fig.~\mdreffig{fig913shor} \textbar{} Shor-code circuit, interaction, and stabilizer diagrams.}}}
\mdcapit{Top: A traditional quantum circuit diagram for the Shor code.}
\mdcapit{Data-qubit preparation and measurement here are shown for the \mdfakespace{}$Z$\mdfakespace{} basis only.}
\mdcapit{The stabilizer and leakage-reduction waves in the dashed box (``Repeated round'') are repeated \mdfakespace{}$n_{\mathrm{rounds}}$\mdfakespace{} times, with \mdfakespace{}$n_{\mathrm{rounds}}$\mdfakespace{} swept.}
\mdcapit{Bottom left: Interaction and stabilizer diagrams for all three waves of syndrome extraction.}
\mdcapit{We separate the two ancilla trajectories in the first wave for clarity (X1a and X1b), but both happen simultaneously.}
\mdcapit{Bottom right: Interaction and stabilizer diagrams for all three waves of leakage reduction.}
\mdcapit{Notation as in Extended Data~Figs.~\mdreffig{fig913surf} (circuit diagram) and \mdreffig{fig913surftraj} (interaction and stabilizer diagrams).}
\par
\end{minipage}
\mdedbottom

\mdedtop
\noindent\begin{minipage}{\linewidth}
{\centering\includegraphics[width=\linewidth,height=0.88\textheight,keepaspectratio]{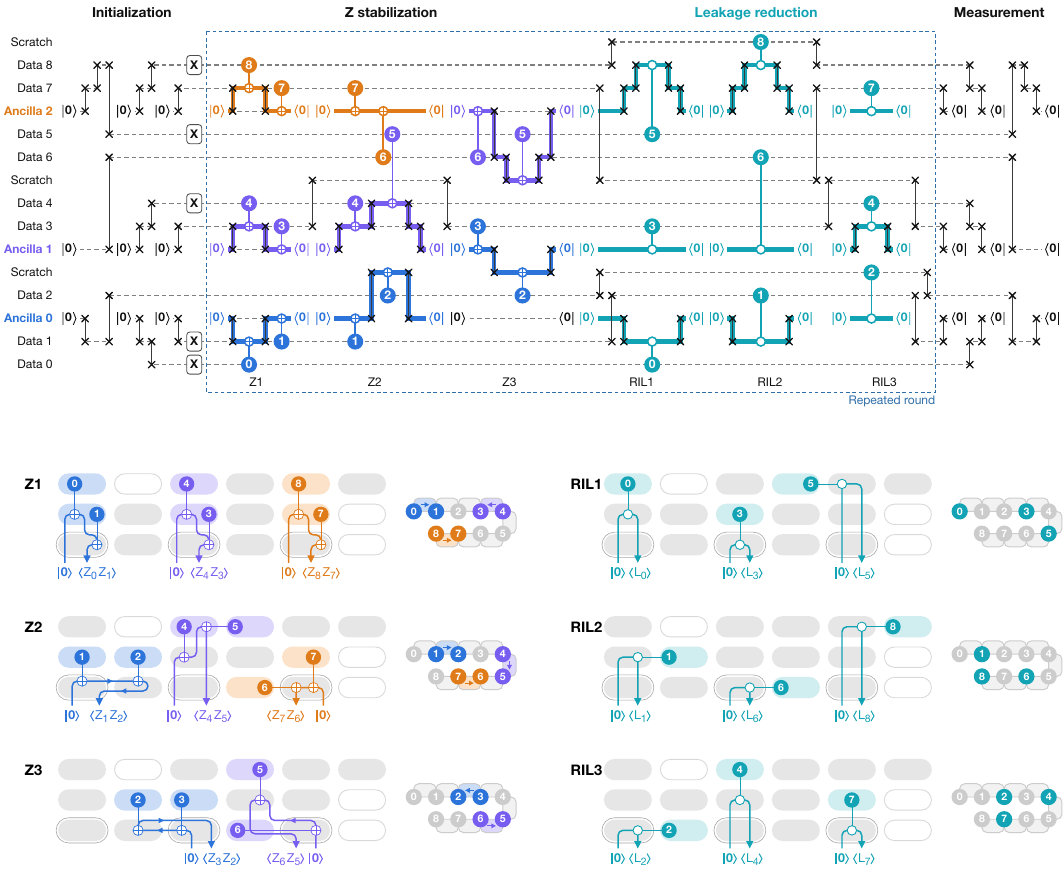}\par}
\par\bigskip
\mdcaptionstyle
\mdcaptiontitle{\textbf{\mdcapit{Extended Data~Fig.~\mdreffig{fig919} \textbar{} Repetition-code circuit, interaction, and stabilizer diagrams.}}}
\mdcapit{Top: A traditional quantum circuit diagram for the \mdfakespace{}$[9,1,9]$\mdfakespace{} repetition-code implementation.}
\mdcapit{Depicted is the variant where the detecting RIL ancillae are measured; in the unmeasured variant they are neither swapped back to the front rail nor measured.}
\mdcapit{The stabilizer and leakage-reduction waves in the dashed box (``Repeated round'') are repeated \mdfakespace{}$n_{\mathrm{rounds}}$\mdfakespace{} times, with \mdfakespace{}$n_{\mathrm{rounds}}$\mdfakespace{} swept.}
\mdcapit{Bottom left: Interaction and stabilizer diagrams for all three waves of syndrome extraction.}
\mdcapit{Bottom right: Interaction and stabilizer diagrams for all three waves of leakage reduction.}
\mdcapit{Notation as in Extended Data~Figs.~\mdreffig{fig913surf} (circuit diagram) and \mdreffig{fig913surftraj} (interaction and stabilizer diagrams).}
\par
\end{minipage}
\mdedbottom

\mdedtop
\noindent\begin{minipage}{\linewidth}
{\centering\includegraphics[width=\linewidth,height=0.88\textheight,keepaspectratio]{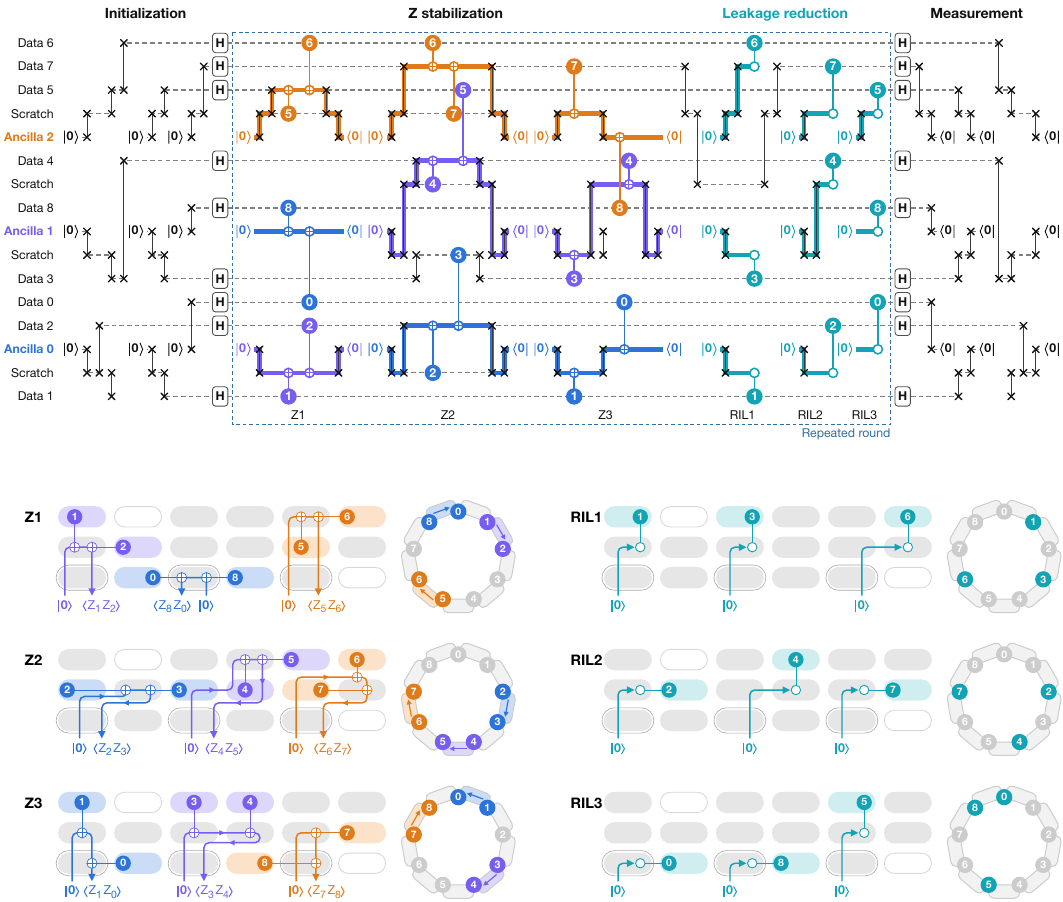}\par}
\par\bigskip
\mdcaptionstyle
\mdcaptiontitle{\textbf{\mdcapit{Extended Data~Fig.~\mdreffig{figstab} \textbar{} Stability experiment circuit, interaction, and stabilizer diagrams.}}}
\mdcapit{Top: A traditional quantum circuit diagram for the stability experiment.}
\mdcapit{The stabilizer and leakage-reduction waves in the dashed box (``Repeated round'') are repeated \mdfakespace{}$n_{\mathrm{rounds}}$\mdfakespace{} times, with \mdfakespace{}$n_{\mathrm{rounds}}$\mdfakespace{} swept.}
\mdcapit{Bottom left: Interaction and stabilizer diagrams for all three waves of syndrome extraction.}
\mdcapit{Bottom right: Interaction and stabilizer diagrams for all three waves of leakage reduction.}
\mdcapit{Notation as in Extended Data~Figs.~\mdreffig{fig913surf} (circuit diagram) and \mdreffig{fig913surftraj} (interaction and stabilizer diagrams).}
\par
\end{minipage}
\mdedbottom

\mdedtop
\noindent\begin{minipage}{\linewidth}
{\centering\includegraphics[width=\linewidth,height=0.6\textheight,keepaspectratio]{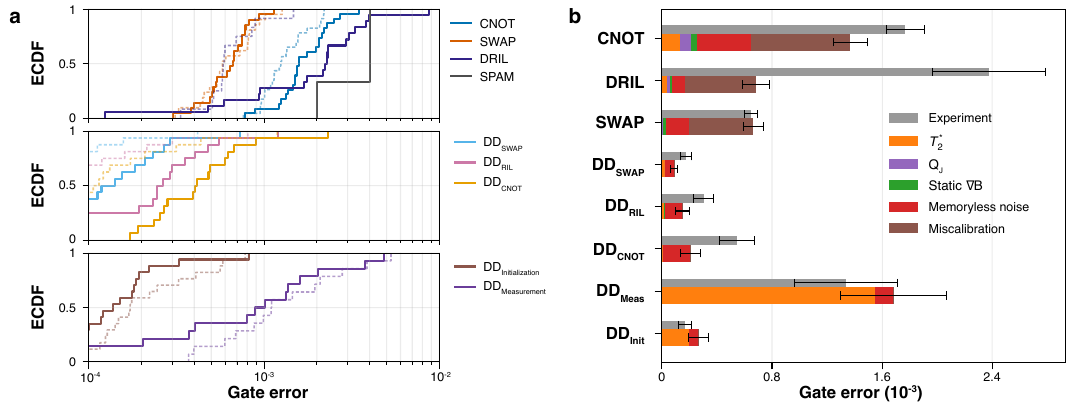}\par}
\par\bigskip
\mdcaptionstyle
\mdcaptiontitle{\textbf{\mdcapit{Extended Data~Fig.~\mdreffig{op_errors_microscopic} \textbar{} Operation errors and microscopic attribution.}}}
\textbf{\mdcapit{a,}}
\mdcapit{Empirical cumulative distribution functions (ECDFs) of operation errors across qubits or qubit pairs.}
\mdcapit{Panels depict error rates of CNOT, DRIL, SWAP, and SPAM (upper), memory error accumulated under dynamical decoupling (DD) during various exchange sequences (middle), and DD error during qubit initialization and measurement (bottom).}
\mdcapit{Solid curves are measurements and lighter dotted curves are predictions from the characterization-informed microscopic error model.}
\mdcapit{CNOT is characterized by two-qubit BIRB~\cite{weinstein2023}, SWAP by two-for-one randomized benchmarking~\cite{helsen2019}, DD by single-qubit BIRB~\cite{andrews2019} and SPAM by assignment fidelity.}
\mdcapit{We benchmark all operations under circuit-like conditions, with all idling qubits simultaneously dynamically decoupled; because of our scheduling rules these decoupling pulses approximate the crosstalk impact of the parallel logic used in these measurements.}
\mdcapit{Characterization of reset-if-leaked errors is described in the Supplementary Information.}
\textbf{\mdcapit{b,}}
\mdcapit{Mean measured and predicted errors for each operation.}
\mdcapit{Thin gray bars show the means of experimentally measured distributions and black bars show \mdfakespace{}$\pm 1 \sigma$\mdfakespace{} uncertainty in those means.}
\mdcapit{The horizontally stacked bars show modeled means attributed to magnetic noise, static magnetic-field gradients, low-frequency charge noise, memoryless exchange noise, and exchange-pulse miscalibration, with black lines showing \mdfakespace{}$\pm 1 \sigma$\mdfakespace{} uncertainty in the modeled means.}
\par
\end{minipage}
\mdedbottom

\FloatBarrier
\mdedtop\noindent\begin{minipage}{\linewidth}
\small
\mdedtablecols
\begin{adjustbox}{max width=\linewidth,center}
\mdtablepart{a}
\begin{tabular}{lrrr}
\toprule
Sequence & Pulses & Clock cycles & Time (ns) \\
\midrule
H & 3 & 48 & 240 \\
SWAP & 15 & 48 & 240 \\
(D)RIL & 21--26 & 96 & 480 \\
(X)CNOT & 37--38 & 144 & 720 \\
INIT & n/a & 422 & 2,110 \\
MEAS & n/a & 2,280 & 11,400 \\
\bottomrule
\end{tabular}
\mdtablepartend
\mdtablepartsep
\mdtablepart{b}
\begin{tabular}{lcrr}
\toprule
Circuit & \mdstackc{Measured\\ DRILs} & \mdstackr{Duration of\\ one SE round} & Repetitions \\
\midrule
$\mdllb 9,1,3\mdrrb _{\mathrm{surface}}$ & Y & 119.735~µs & 50,000 \\
$\mdllb 9,1,3\mdrrb _{\mathrm{Shor}}$ & N & 65.535~µs & 50,000 \\
$\mdllb 7,1,3\mdrrb _{\mathrm{color}}$ & N & 136.325~µs & 50,000 \\
$[9,1,9]$ & Y & 94.525~µs & 3,000,000/length \\
9-qubit stability & N & 60.750~µs & 3,000,000/length \\
\bottomrule
\end{tabular}
\mdtablepartend
\end{adjustbox}
\par\medskip
\par\smallskip
\mdcaptionstyle
\mdcaptiontitle{\textbf{\mdcapit{Extended Data~Table~\mdreftab{durations} \textbar{} Operation and circuit durations.}}}
\textbf{\mdcapit{a,}}
\mdcapit{Number of exchange pulses, 5-ns clock cycles and total duration of each operation.}
\mdcapit{Rows (D)RIL and (X)CNOT cover RIL and DRIL, and CNOT and XCNOT; pulse ranges cover the sequence variants required by the two layouts of qubit pairs (`ztnntz' and `ntzztn').}
\mdcapit{State preparation (INIT) and measurement (MEAS) use no exchange pulses on the qubits undergoing SPAM operations.}
\textbf{\mdcapit{b,}}
\mdcapit{Duration of one round of syndrome extraction (SE) and number of experimental repetitions for each circuit.}
\mdcapit{`Measured DRILs' indicates whether the detecting reset-if-leaked ancillae are measured to herald leakage.}
\mdcapit{For the repetition code and stability experiment, the product of the number of rounds and the number of repetitions is fixed.}
\par
\end{minipage}
\mdedbottom

\mdedtop
\noindent\begin{minipage}{\linewidth}
{\centering\includegraphics[width=\linewidth,height=0.6\textheight,keepaspectratio]{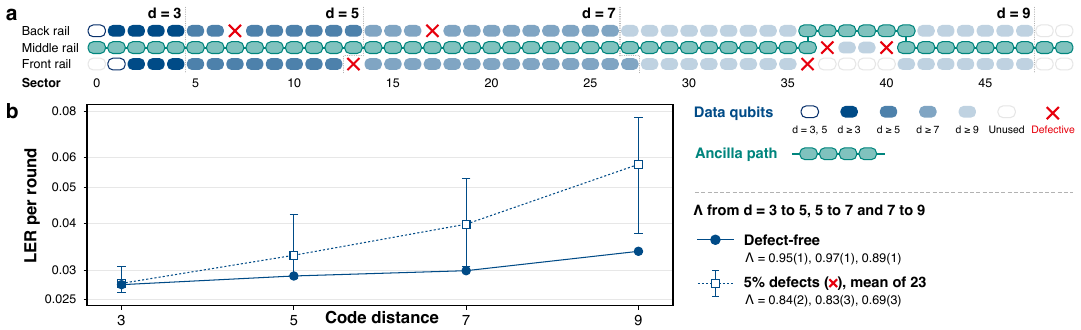}\par}
\par\bigskip
\mdcaptionstyle
\mdcaptiontitle{\textbf{\mdcapit{Extended Data~Fig.~\mdreffig{proj_larger_codes} \textbar{} Projection to larger codes.}}}
\textbf{\mdcapit{a,}}
\mdcapit{Rotated surface codes of distance 3, 5, 7 and 9 compiled onto one sampled three-rail array with 5\% defective sites (red crosses), extended along its long axis.}
\mdcapit{Data qubits (blue, shaded by the smallest distance whose code uses them) reside mostly on the front and back rails, and ancillae move along a path (green) on the middle rail that detours around defects; dotted lines mark the end of each code's data qubits.}
\mdcapit{Ancillae are prepared and measured only at front-rail sites, and each larger code keeps the ancilla path and nearly all data qubits of the smaller ones; the two unfilled markers are data qubits used only at \mdfakespace{}$d = 3$\mdfakespace{} and 5.}
\textbf{\mdcapit{b,}}
\mdcapit{Simulated LER, averaged over the \mdfakespace{}$Z$\mdfakespace{} and \mdfakespace{}$X$\mdfakespace{} bases, versus code distance, using the event-based model with DRIL leakage reduction of every data qubit in each round.}
\mdcapit{The solid line shows the defect-free array, and the dotted line the mean over 23 sampled arrays with 5\% defective sites, with bars spanning their range.}
\mdcapit{The legend gives \mdfakespace{}$\Lambda_{3/5}$, \mdfakespace{}$\Lambda_{5/7}$\mdfakespace{} and \mdfakespace{}$\Lambda_{7/9}$\mdfakespace{} with the \mdfakespace{}$\pm 1\sigma$\mdfakespace{} uncertainty in the last digit, from resampling the arrays for the mean.}
\mdcapit{The 23 arrays are those of the 24 sampled that can host every distance up to 9.}
\mdcapit{Each point combines memory experiments at \mdfakespace{}$n_{\mathrm{rounds}}=d$\mdfakespace{} and \mdfakespace{}$n_{\mathrm{rounds}}=2d$\mdfakespace{} with 262,144 shots each, decoded with cMWPM using the DRIL heralds as soft erasures; \mdfakespace{}$\pm 1\sigma$\mdfakespace{} uncertainties of the defect-free LERs are smaller than the markers.}
\mdcapit{Charge-reconfiguration events are not included.}
\par
\end{minipage}
\mdedbottom

\FloatBarrier
\twocolumngrid

\FloatBarrier
\onecolumngrid
\clearpage
\pdfbookmark[0]{Supplementary Information}{mdbookmark.si}
\begin{center}
{\large\bfseries Flexible quantum error correction in silicon:\\ Supplementary Information\par}
\medskip
IBM Silicon Spin Qubit Team\\
{\small\itshape IBM Research, Malibu, CA, USA}\\
\end{center}
\bigskip
\twocolumngrid
\renewcommand{\citenumfont}[1]{\sirefprefix#1}
\renewcommand{\bibnumfmt}[1]{[\sirefprefix#1]}
\setcounter{section}{0}
\renewcommand{\thesection}{S\arabic{section}}
\renewcommand{\theHsection}{SI.\arabic{section}}
\makeatletter
\def\@seccntformat#1{\csname the#1\endcsname.\quad}
\makeatother
\setcounter{secnumdepth}{2}
\setcounter{equation}{0}
\renewcommand{\theequation}{S\arabic{equation}}
\renewcommand{\theHequation}{SI.\arabic{equation}}
\let\addcontentsline\mdaddcontentsline
\setcounter{tocdepth}{2}
\tableofcontents
\par\vspace{2\baselineskip}  
\raggedbottom

This Supplementary Information begins by assessing how well our end-to-end model agrees with the hardware at every scale, from microscopic noise to logical error rates; this model-hardware agreement frames the sections that follow.\mdpg{589}
We then detail the characterization of microscopic noise and the resulting operation error attribution, compare detector-event fractions between experiment and model, describe the construction of the leakage-aware detector error models, tabulate logical error rates for all experiments and decoders, and describe the charge-reconfiguration events seen in the stability experiment.\mdpg{590}

\section{Model-hardware agreement}\mdseclabel{S1}
The path to a fault-tolerant quantum computer passes through countless forks of architecture and engineering design decisions.\mdpg{594}
A successful path requires optimization of all aspects of the quantum computer, including the qubit chip, interconnects, control electronics, code selection, decoder, and algorithm compilation.\mdpg{595}
An accurate model that turns component specifications and operational choices into predictions of logical-qubit performance is an indispensable tool in accelerating that optimization (Fig.~\mdreffig{MHA}a).\mdpg{596}
In that sense, a verified model raises the value of QEC results on small-scale QPUs, as accurate error attribution builds confidence in the requirements and performance of future devices (Fig.~\mdreffig{MHA}b).\mdpg{597}
We use the shorthand model-hardware agreement (MHA) for the process of generating and verifying such an end-to-end model of a QPU's performance.\mdpg{598}
As QPUs become larger and more complicated, MHA remains an ongoing challenge.\mdpg{599}
This section summarizes our current successes and failures toward that goal and serves as a guide to the rest of this Supplementary Information, which supplies the details at each scale.\mdpg{600}

\begin{figure}[tbp]
{\centering\includegraphics[width=\columnwidth,height=0.6\textheight,keepaspectratio]{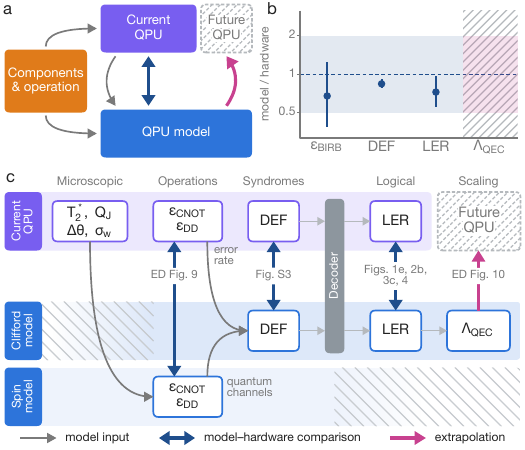}\par}
\par\smallskip
\mdcaptionstyle
\mdcaptiontitle{\textbf{\mdcapit{\mdsifiglabel{MHA} Model-hardware agreement.}}}
\textbf{\mdcapit{a,}}
\mdcapit{Components and operations determine both the current QPU and its model; measured QPU properties inform the model, whose validated predictions can then be extrapolated to a future QPU.}
\textbf{\mdcapit{b,}}
\mdcapit{Model-to-hardware ratios for operation errors measured by BIRB, detector-event fractions (DEFs), and logical error rates (LERs).}
\mdcapit{Markers are equal-weight geometric means across operation or circuit classes and whiskers span their 16th–84th percentiles.}
\mdcapit{The shaded band denotes factor-of-two agreement.}
\mdcapit{The \mdfakespace{}$\Lambda_\mathrm{QEC}$\mdfakespace{} column is an unverified extrapolation to larger codes.}
\textbf{\mdcapit{c,}}
\mdcapit{Verification chain from microscopic parameters to operation errors, syndrome DEFs, LERs and QEC scaling.}
\mdcapit{Arrow tags identify the corresponding comparisons in this work.}
\par
\end{figure}

\begin{figure*}[tbp]
{\centering\includegraphics[width=\textwidth,height=0.6\textheight,keepaspectratio]{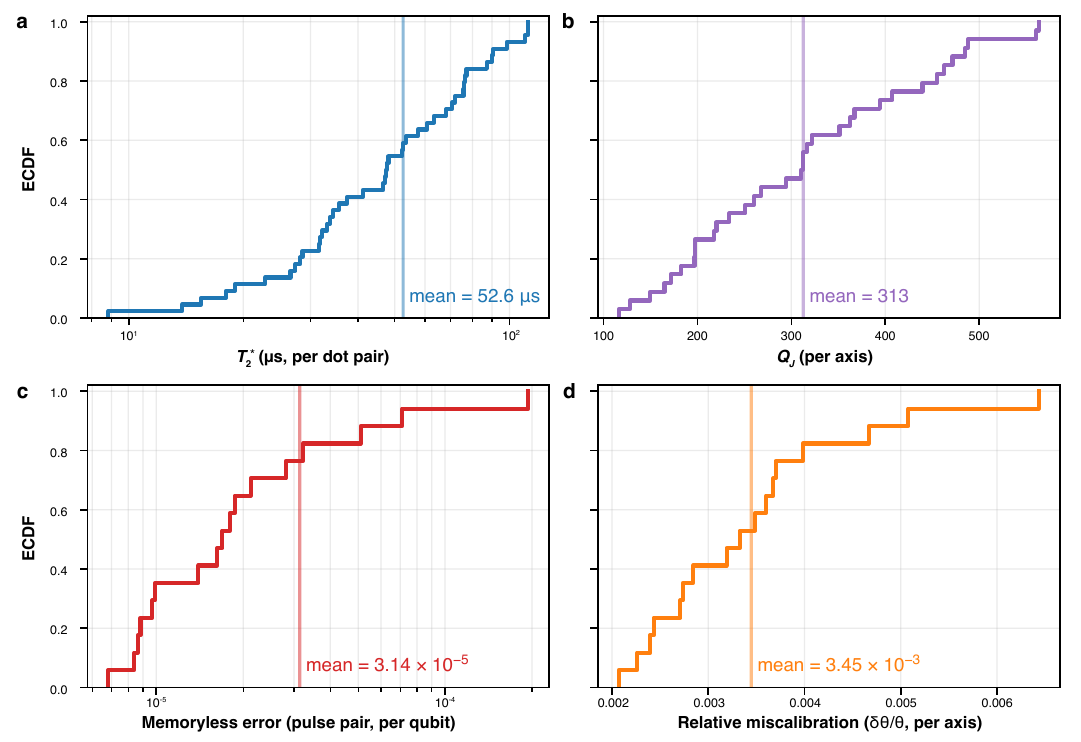}\par}
\par\smallskip
\mdcaptionstyle
\mdcaptiontitle{\textbf{\mdcapit{\mdsifiglabel{microscopics} ECDFs of microscopic error terms.}}}
\textbf{\mdcapit{a,}}
\mdcapit{$T_2^*$\mdfakespace{} is measured by free decay of a singlet located on a given pair of dots.}
\textbf{\mdcapit{b,}}
\mdcapit{$Q_J$\mdfakespace{} is measured by decay of exchange oscillations embedded in a magnetic decoupling sequence.}
\textbf{\mdcapit{c,}}
\mdcapit{Memoryless error (e.g.\@ white noise) is measured by decay of a decoupling sequence and is described in more detail in Sec.~\mdrefsec{Memoryless noise}.}
\textbf{\mdcapit{d,}}
\mdcapit{Exchange miscalibration (in relative angular error) is more challenging to measure, and our approach is described in depth in Sec.~\mdrefsec{Purity benchmarking}.}
\par
\end{figure*}
\begin{figure}[tbp]
{\centering\includegraphics[width=\columnwidth,height=0.6\textheight,keepaspectratio]{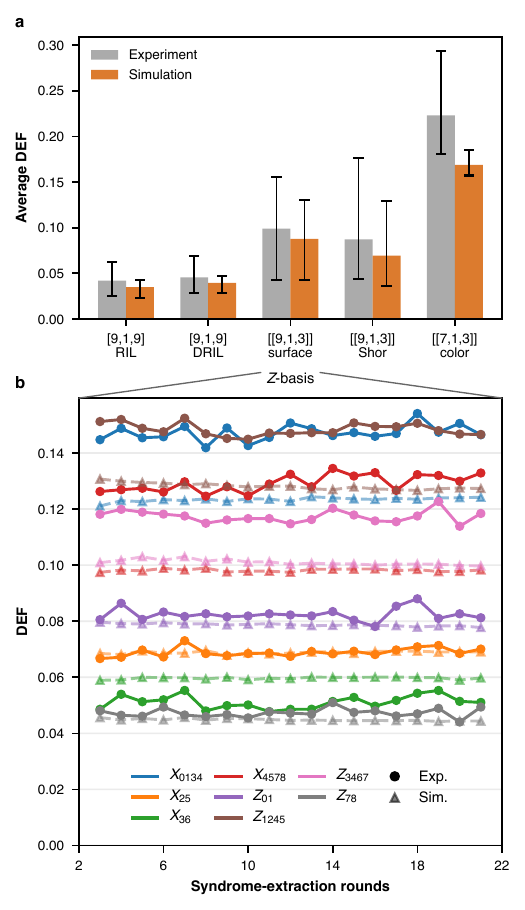}\par}
\par\smallskip
\mdcaptionstyle
\mdcaptiontitle{\textbf{\mdcapit{\mdsifiglabel{defcompare} Experimental and simulated detector-event fractions.}}}
\textbf{\mdcapit{a,}}
\mdcapit{Detector-event fractions (DEFs) averaged over all rounds and detectors for each circuit. Gray bars are experiment and orange bars are event-based simulation. Whiskers span the minimum to maximum DEF across syndrome detectors and sampled round counts.}
\textbf{\mdcapit{b,}}
\mdcapit{DEF versus round count for the heralded \mdfakespace{}$\mdllb 9,1,3\mdrrb _{\mathrm{surface}}$\mdfakespace{} circuit in the \mdfakespace{}$Z$\mdfakespace{} basis. Colors identify detectors; circles and solid curves show experiment, while translucent triangles and dashed curves show simulation.}
\par
\end{figure}
Figure~\mdreffig{MHA}c shows the part of our MHA approach used in this work, namely spin-level and qubit-level simulations of quantum circuits, running from microscopic error sources on the left to the error of a logical qubit block on the right.\mdpg{616}
Additional models, such as those of the SiGe quantum well, the electronics of our cryo-controller, interconnect signal integrity, or decoder speed constraints of a full-scale fault-tolerant quantum computer, are of equal importance but are not covered here.\mdpg{617}
Because each model draws on information from smaller scales, either from QPU characterization data or from another model, our MHA forms a graph of connected metrics.\mdpg{618}
At every scale, one or more models can be compared directly with the QPU, building confidence for results at larger scales.\mdpg{619}
Vertical arrows in Fig.~\mdreffig{MHA}c mark these comparisons, and their tags identify where the corresponding data appear in the main text and below.\mdpg{620}

At the operation level, we compare physical-qubit operation errors ($\epsilon_{\mathrm{CNOT}}$, \mdfakespace{}$\epsilon_{\mathrm{DD}}$, etc.) measured by randomized benchmarking against spin-level state-vector simulations of the same one- and two-qubit operations, using microscopic noise characterized directly on the QPU under test (Extended Data~Fig.~\mdreffig{op_errors_microscopic}; Sec.~\mdrefsec{Operation performance}).\mdpg{622}
We find excellent agreement for CNOT, SWAP, and dynamical decoupling (DD) during SPAM.\mdpg{623}
DD during gates is underestimated by our model by about a factor of 2, which we hypothesize is caused by an underestimate of the memoryless pulse noise during RB.\mdpg{624}
The DRIL gate error shows the largest disagreement, with the model off by about a factor of 3.\mdpg{625}
This is not surprising, as benchmarking a two-qubit, non-unitary gate via single-qubit RB with subtraction of the overhead operations is not an ideal approach (Sec.~\mdrefsec{RB of (D)RIL operations}).\mdpg{626}
We also suspect that initialization error is more context-sensitive than allowed for in our current model, further contributing to the poor DRIL error estimation.\mdpg{627}
These failures of MHA indicate the value of future study of memoryless pulse noise, initialization error, and DRIL performance.\mdpg{628}

At the circuit level, we find generally good agreement between experimentally measured detector-event fractions (DEFs) and those produced by qubit-level simulations of Clifford and leakage errors in the tableau simulator described in Methods (Fig.~\mdreffig{defcompare}; Sec.~\mdrefsec{Detector-event fraction}).\mdpg{630}
However, the simulated DEFs of the \mdfakespace{}$\mdllb 9,1,3\mdrrb _{\mathrm{Shor}}$\mdfakespace{} and \mdfakespace{}$\mdllb 7,1,3\mdrrb _{\mathrm{color}}$\mdfakespace{} codes are 20\% and 24\% lower than experiment, respectively.\mdpg{631}
We hypothesize that both of these larger disagreements are traceable back to the two aforementioned shortcomings in our attribution of gate-operation errors: initialization error and memoryless noise.\mdpg{632}
In the Shor code, leakage back-action caused by initialization errors (Sec.~\mdrefsec{Ancilla-initialization leakage}) makes it very sensitive to the magnitude of SPAM error (main text, Fig.~2c).\mdpg{633}
Because syndrome extraction in the color code is serial, its performance depends strongly on memoryless error from its many DD operations.\mdpg{634}
Another type of outlier is the presence of shots with large excursions in some DEFs, which we attribute to charge-reconfiguration events (Sec.~\mdrefsec{Metastable charge configurations}); these are quite rare and not included in our models, but future work should study their impact on memory experiment performance.\mdpg{635}

Our validated models of operation-level performance also provide the detector error models (DEMs) with which we decode both measured and simulated syndromes (Sec.~\mdrefsec{Leakage-aware DEM construction}).\mdpg{637}
The logical error rates (LERs) show the same pattern as the DEFs (Fig.~\mdreffig{MHA}b; Sec.~\mdrefsec{Logical performance}): again the \mdfakespace{}$\mdllb 9,1,3\mdrrb _{\mathrm{Shor}}$\mdfakespace{} and \mdfakespace{}$\mdllb 7,1,3\mdrrb _{\mathrm{color}}$\mdfakespace{} code LERs are elevated in experiment compared to simulation (main text, Fig.~2b).\mdpg{638}
However, closing the gap in DEF in those cases would bring the LERs into good agreement, allowing us to focus on a simpler metric in improving MHA.\mdpg{639}

Finally, having validated this model at multiple scales, we extend the qubit-level Clifford-and-leakage tableau simulation to larger systems (main text and Methods, `Projection to larger codes'; Extended Data~Fig.~\mdreffig{proj_larger_codes}).\mdpg{641}
This allows us to predict which performance improvements are critical for a future QPU to reach sufficiently low logical error rates.\mdpg{642}

\section{Operation performance}\mdseclabel{S2}

Here we explore what error sources are limiting the physical qubit operations on the device, providing the details behind the operation fidelities and microscopic attribution summarized in Methods and Extended Data~Fig.~\mdreffig{op_errors_microscopic}.\mdpg{647}
First, we characterize microscopic noise sources with axis- or qubit-specific measurement protocols which target different mechanisms.\mdpg{648}
Then, we perform spin-level simulations of qubit operations in the presence of each noise source to derive a heuristic of its impact on operation fidelity.\mdpg{649}
Finally, we measure each operation's fidelity using blind interleaved RB~\cite{si:weinstein2023} and compare it with the resulting operation error attribution.\mdpg{650}
The subsections below follow this order: magnetic noise, memoryless noise, charge noise, and coherent miscalibration, followed by benchmarking of the leakage-reduction gadgets and the error attribution that combines them.\mdpg{651}

\subsection{Microscopic parameter distributions}\mdseclabel{S2.A}

In Fig.~\mdreffig{microscopics} we present empirical cumulative distribution functions (ECDFs) of four key types of noise for our QPU.\mdpg{656}
All parameters are derived from spin-pair or qubit-specific measurements, and are distinct from the interleaved randomized benchmarking that went into Extended Data~Fig.~\mdreffig{op_errors_microscopic}.\mdpg{657}
In the following sections, we will describe in greater detail how each parameter is measured.\mdpg{658}

\subsection{\texorpdfstring{Magnetic noise ($T_2^*$)}{Magnetic noise (T₂*)}}\mdseclabel{S2.B}
When the magnetic field experienced by each spin differs, the information encoded in DFS qubits oscillates, including into leakage states.\mdpg{674}
If that magnetic field gradient fluctuates in time, those oscillations become decoherence.\mdpg{675}
We measure the severity of this decoherence by preparing a singlet state across two dots, letting them sit idle for a swept duration, and then measuring the spin pair.\mdpg{676}
There are two contributors to this decoherence: local dynamic field gradients, caused by changes in the polarization of hyperfine-coupled magnetic \mdfakespace{}$^{29}$Si and \mdfakespace{}$^{73}$Ge nuclei in or near the quantum well, and static field gradients, caused by stray currents or magnetization near the qubit array.\mdpg{677}
Dynamic gradients fluctuate slowly and generally cause a Gaussian decay envelope, while static gradients cause a coherent oscillation.\mdpg{678}
A fit of the singlet survival probability to\mdpg{679}
\begin{equation}
P(t) = A + B e^{-(t/T_2^*)^2} \cos(\omega t)
\end{equation}
allows us to extract both a characteristic decay ($T_2^*$, Fig.~\mdreffig{microscopics}a) and an oscillation (angular) frequency \mdfakespace{}$\omega$.\mdpg{683}
To extract the static field, we invert the values of \mdfakespace{}$\omega$\mdfakespace{} across many (sometimes distant) dot pairs to fit a linear magnetic gradient extending across the quantum-dot array.\mdpg{684}
To accurately model DD sequences, we must also account for Larmor resonances~\cite{si:kerckhoff2021}, which depend on the magnetic-field magnitude (roughly Earth's field).\mdpg{685}

\subsection{\texorpdfstring{Memoryless noise and \mdfakespace{}$\sigma_{\mathrm{w}}$}{Memoryless noise and σ\textunderscore{}w}}\mdseclabel{S2.C}
Magnetic noise is largely refocused by fast decoupling sequences, which instead expose error that has no memory between pulses.\mdpg{689}
When we refer to ``memoryless noise'', we mean error terms that cause the rapid decay of fast decoupling sequences~\cite{si:sun2024}.\mdpg{690}
We expect magnetic noise, \mdfakespace{}\ensuremath{1/f} charge noise, and miscalibration to be effectively decoupled by these sequences at present noise values.\mdpg{691}
By using ``blind'' variants of this measurement which track both singlet and triplet branches, akin to blind randomized benchmarking~\cite{si:andrews2019}, we observe this decoherence is typically not associated with leakage.\mdpg{692}
The residual error is most naturally attributed either to exchange noise which fluctuates on a timescale similar to or faster than the pulse repetition interval (voltage or pulse-width fluctuations), or to singlet-triplet relaxation during exchange.\mdpg{693}
The quantity is measured per qubit, and in Fig.~\mdreffig{microscopics}c (microscopic parameter distributions) is denominated on a per-pulse-pair basis, i.e.\@ one pulse each on the qubit's \mdfakespace{}$N$\mdfakespace{} and \mdfakespace{}$Z$\mdfakespace{} exchange axes.\mdpg{694}

Note that due to the symmetry of the DD sequence, the majority of errors due to memoryless noise occur along Pauli \mdfakespace{}$X$\mdfakespace{} and \mdfakespace{}$Z$\mdfakespace{} channels.\mdpg{696}
This asymmetry is evident in simulations, in which we model memoryless noise by a standard deviation \mdfakespace{}$\sigma_{\mathrm{w}}$\mdfakespace{} in the angle of \mdfakespace{}$\pi$\mdfakespace{} pulses.\mdpg{697}
Assuming \mdfakespace{}$\sigma_{\mathrm{w}}$\mdfakespace{} is caused by voltage noise, and that exchange is linearly dependent on voltage near the calibrated operating point, exchange angles are modified according to:\mdpg{698}
\begin{equation}
\theta \to \theta + \sqrt{\theta/\pi} \times \mathcal{N}(0,\pi \sigma_{\mathrm{w}}),
\end{equation}
where \mdfakespace{}$\mathcal{N}(\mu,\sigma)$\mdfakespace{} is the normal distribution.\mdpg{702}
Simulations find that the Pauli \mdfakespace{}$Y$\mdfakespace{} error for a single cycle of DD (three pulse pairs) is roughly \mdfakespace{}$12 \pi \sigma_{\mathrm{w}}^4$, compared to \mdfakespace{}$2 \pi \sigma_{\mathrm{w}}^2$\mdfakespace{} each for the \mdfakespace{}$X$\mdfakespace{} and \mdfakespace{}$Z$\mdfakespace{} channels.\mdpg{703}
This allows us to relate the \mdfakespace{}$Y$-basis DD error per pair to a two-axis average of \mdfakespace{}$\sigma_{\mathrm{w}}$, according to\mdpg{704}
\begin{equation}
\sigma_{\mathrm{w}} = \sqrt{ \frac{3 \epsilon_{\mathrm{pp}}^{\mathrm{DD},y}}{4 \pi} }.
\end{equation}
Memoryless pulse error may arise from voltage or pulse-width noise in the relevant frequency band, including contextual effects that are deterministic but effectively randomized in use.\mdpg{708}

\subsection{\texorpdfstring{Charge noise ($Q_J$)}{Charge noise (Q\textunderscore{}J)}}\mdseclabel{S2.D}
Low-frequency (\ensuremath{1/f}) charge noise, by contrast, is slow enough to persist across many pulses, and we quantify it through the quality factor \mdfakespace{}$Q_J$, which describes the accumulated exchange angle, in units of full oscillations ($2 \pi$), after which the exchange-oscillation contrast decays by a factor of \mdfakespace{}$1/e$\mdfakespace{} (Fig.~\mdreffig{microscopics}b).\mdpg{712}
This definition makes \mdfakespace{}$Q_J$\mdfakespace{} directly comparable to the charge noise parameter \mdfakespace{}$N_{\mathrm{osc}}$, which was measured using a different experimental protocol and reported in previous works~\cite{si:reed2016,si:abraham2026}.\mdpg{713}
Rather than continuous exchange, as reported by \mdfakespace{}$N_{\mathrm{osc}}$, or repeated single-axis pulsing, which closely resembles our axis calibration routine, we rely on repetitions of the six-pulse DD sequence with the final angle modified from \mdfakespace{}$\pi$\mdfakespace{} to \mdfakespace{}$\pi + \delta \theta$.\mdpg{714}
We use \mdfakespace{}$\delta \theta = \pi / 4$, and fit the characteristic decay \mdfakespace{}$\tau$\mdfakespace{} of the oscillation contrast, in units of repetitions \mdfakespace{}$n$, with\mdpg{715}
\begin{equation}
P(n) = A + B e^{-(n/\tau)^2}
\end{equation}
As eight repetitions accumulate an excess exchange angle of \mdfakespace{}$2 \pi$, we report \mdfakespace{}$Q_J = \tau/8$.\mdpg{719}

This form assumes quasi-static \mdfakespace{}\ensuremath{1/f} noise is the primary source of error, as white noise results in an exponential, not Gaussian, envelope.\mdpg{721}
Nonetheless, if white noise led to a faster decay than the colored noise considered above, an erroneous fit of a Gaussian to an exponential could occur.\mdpg{722}
Our effective white noise can be bounded by the mean memoryless error per pulse pair of \mdfakespace{}$3.14 \times 10^{-5}$\mdfakespace{} (Fig.~\mdreffig{microscopics}c), yielding a mean of \mdfakespace{}$\sigma_{\mathrm{w}} \leq 2.7 \times 10^{-3}$.\mdpg{723}
With pure white noise of this magnitude, our approach would lead to an exponential decay that, under the Gaussian fitting, would report a mean \mdfakespace{}$Q_J$\mdfakespace{} of roughly 600.\mdpg{724}
As the measured mean \mdfakespace{}$Q_J$\mdfakespace{} (313) is only a factor of two smaller than this estimate, it is possible that memoryless noise is a substantial portion of our allocated \mdfakespace{}\ensuremath{1/f} charge noise.\mdpg{725}
If \mdfakespace{}$Q_J$\mdfakespace{} were a larger contribution to circuit performance, a more careful investigation of this breakdown would be warranted.\mdpg{726}
Note that for a \textit{single} gate operation, the colored noise is sufficiently slow to be treated as a miscalibration, but its value is eclipsed by the magnitude of \textit{coherent} miscalibration that is measured with purity benchmarking, discussed in Sec.~\mdrefsec{Purity benchmarking}.\mdpg{727}

\subsection{\texorpdfstring{Purity benchmarking for miscalibration ($\delta \theta/\theta$)}{Purity benchmarking for miscalibration (δθ/θ)}}\mdseclabel{S2.E}
The incoherent error sources above are substantial but do not account for all of the benchmarked error.\mdpg{731}
We see a substantial amount of coherent exchange error, e.g.\@ as measured in speckle purity benchmarking~\cite{si:arute2019,si:abbitt2026}.\mdpg{732}
The majority of this error is contextual; i.e., the calibration context differs from the use-case context (error correction).\mdpg{733}
Some of this comes from interconnect- and device-level crosstalk, but most comes from memory effects in signal generation.\mdpg{734}
While we work to mitigate that source of error, for present purposes we characterize its magnitude empirically and cross-check against electrical modeling.\mdpg{735}
To make the characterization context more similar to the use-case context, we turn to single-qubit purity randomized benchmarking~\cite{si:wallman2015}, which allows us to estimate coherent error for single-qubit Cliffords (Fig.~\mdreffig{microscopics}d).\mdpg{736}

This coherent error can be related to an effective \mdfakespace{}$\delta\theta/\theta$\mdfakespace{} using spin-level simulations of single-qubit randomized benchmarking with miscalibrated exchange.\mdpg{738}
There are a number of possible models for miscalibration (e.g.\@ every angle-axis pair is uniquely miscalibrated, every axis has a multiplicative miscalibration, etc.).\mdpg{739}
In practice, we find the inferred \mdfakespace{}$\delta\theta/\theta$\mdfakespace{} depends only weakly on the choice of model, suggesting that exchange sequences largely erase any differences in the exact miscalibration model.\mdpg{740}
We then use similar simulations of two-qubit benchmarking to find a relative sensitivity, and can convert qubit-pair-averaged miscalibration from single-qubit error to two-qubit error for a specified gate.\mdpg{741}
It is possible for static magnetic gradients to appear as error with some non-trivial purity, but we estimate that contribution to be low due to sweeps of inter-pulse duration which should quadratically magnify that error.\mdpg{742}

\subsection{RB of (D)RIL operations}\mdseclabel{S2.F}
The protocols above characterize unitary exchange operations; the key step in the leakage-reduction gadgets, the (detecting) reset-if-leaked, or (D)RIL, is not unitary and requires a different approach.\mdpg{746}
For this work we characterize the performance of (D)RIL as a single-qubit operation by embedding an entire LRU into single-qubit blind randomized benchmarking, giving an error \mdfakespace{}$\epsilon_{\mathrm{LRU}}^{\mathrm{data}}$.\mdpg{747}
We then subtract out error from other elements of the LRU: ancilla initialization error (half of \mdfakespace{}$\epsilon_{\mathrm{SPAM}}^{\mathrm{ancilla}}$), errors associated with any SWAPs, \mdfakespace{}$\epsilon_{\mathrm{SWAP}}^{\mathrm{ancilla}}$, that the LRU requires to move the ancilla singlet into position, and error in the data-qubit decoupling during initialization and ancilla routing, \mdfakespace{}$\epsilon_{\mathrm{DD}}^{\mathrm{data}}$, yielding\mdpg{748}
\begin{equation}
\epsilon_{\mathrm{(D)RIL}}^{\mathrm{data}} = \epsilon_{\mathrm{LRU}}^{\mathrm{data}} - \left( \sum \epsilon_{\mathrm{DD}}^{\mathrm{data}} + \sum \epsilon_{\mathrm{SWAP}}^{\mathrm{ancilla}} + \frac{1}{2} \epsilon_{\mathrm{SPAM}}^{\mathrm{ancilla}} \right).
\end{equation}

This subtraction gives the total error of the (D)RIL on the data qubit, but not its division into Pauli and leakage error, because the LRUs in the benchmarking sequence reset leaked states and the fitted leakage is close to zero.\mdpg{753}
We instead derive this division from the microscopic modeling and GAQQMap (Methods, `Simulation model'), applied to the full two-qubit exchange sequence and evaluated on the data qubit, which give each (D)RIL sequence's leakage probability \mdfakespace{}$\epsilon_{\mathrm{leak}}^{\mathrm{(D)RIL}}$\mdfakespace{} and the relative weights of its Pauli errors.\mdpg{754}
A leak introduced by the LRU is reset by the next LRU in the benchmarking sequence, after which the outcome is random, so it adds only \mdfakespace{}$\epsilon_{\mathrm{leak}}^{\mathrm{(D)RIL}}/2$\mdfakespace{} to the BIRB error; the Pauli part of the (D)RIL error is therefore \mdfakespace{}$\epsilon_{\mathrm{(D)RIL}}^{\mathrm{data}}-\epsilon_{\mathrm{leak}}^{\mathrm{(D)RIL}}/2$.\mdpg{755}
In our simulations (Methods, `Simulation model'), if the data qubit is encoded and the ancilla is \mdfakespace{}$\ket{0}$, (D)RIL applies Pauli and leakage error channels on the data qubit following these derived values.\mdpg{756}
If the data qubit is leaked and the ancilla is in \mdfakespace{}$\ket{0}$, the leaked data qubit is reset and the DRIL bit is set, with no error channels applied.\mdpg{757}
If the ancilla is in \mdfakespace{}$\ket{1}$\mdfakespace{} or leaked, the (D)RIL leaks an encoded data qubit with probability 48–68\%, depending on the sequence, leaves an already leaked data qubit leaked with probability 66–85\%, and sets the DRIL bit with probability 77–89\%.\mdpg{758}
The same channels enter the leakage-aware DEMs (Sec.~\mdrefsec{Leakage-aware DEM construction}).\mdpg{759}
More direct measurement of (D)RIL error rates is the subject of ongoing work.\mdpg{760}

\subsection{Operation error attribution}\mdseclabel{S2.G}
We now combine the microscopic parameters above into a predicted error for each operation, which we compare with the benchmarked errors in Extended Data~Fig.~\mdreffig{op_errors_microscopic}b.\mdpg{763}
We use the following formula for most 1Q and 2Q operations (H, CNOT, XCNOT, SWAP, RIL, DRIL):\mdpg{764}
\begin{equation}
\begin{aligned}
\epsilon^{g}_{\mathrm{BIRB}} &= \epsilon_{T_2^*}^{g} + \epsilon_{\nabla B}^{g} + \epsilon_{Q_J}^{g} + \epsilon_{\mathrm{miscal}}^{g} + \epsilon_{\sigma_{\mathrm{w}}}^{g}, \\
\epsilon_{T_2^*}^{g} &= C_B^{g} \left(t_{\mathrm{pp}}^{g} / T_2^* \right)^{2}, \\
\epsilon_{\nabla B}^{g} &= C_B^{g} \left( t_{\mathrm{pp}}^{g} \right)^2 \left( C_{B_x}^{q} (\partial_x B)^2 + C_{B_y}^{q} (\partial_y B )^2 \right), \\
\epsilon_{Q_J}^{g} &= C_J^{g} / Q_J^2, \\
\epsilon_{\mathrm{miscal}}^{g} &= C_{\mathrm{miscal}}^{g} (\delta \theta / \theta)^2, \\
\epsilon_{\sigma_{\mathrm{w}}}^{g} &= C_{\mathrm{w}}^{g} \sigma_{\mathrm{w}}^2,
\end{aligned}
\end{equation}
where superscripts of \mdfakespace{}$g$\mdfakespace{} define gate-specific (operation-specific) values (e.g.\@ for CNOT, SWAP, etc.), superscripts of \mdfakespace{}$q$\mdfakespace{} define qubit-layout-specific values (horizontal vs vertical pairs, for the term that couples to the planar gradient of \mdfakespace{}$B$), \mdfakespace{}$C_*^{*}$\mdfakespace{} are heuristic coefficients fitted to simulations of the dependence of gate error on other variables, \mdfakespace{}$t_{\mathrm{pp}}$\mdfakespace{} is the average pulsing cadence (16~ns for a 2Q operation here),\mdpg{776}
and \mdfakespace{}$\nabla B = (\partial_x B, \partial_y B) = 2 \pi \times (2.51, 3.14)$\mdfakespace{}~kHz describes a linear gradient in Larmor frequency determined from a fitted average dot-to-dot frequency \mdfakespace{}$\omega$\mdfakespace{} across the \mdfakespace{}$x$–$y$\mdfakespace{} plane of our device.\mdpg{777}
All other terms ($T_2^*$, \mdfakespace{}$Q_J$, \mdfakespace{}$\delta \theta / \theta$, and \mdfakespace{}$\sigma_{\mathrm{w}}$) are extracted \textit{in situ} via qubit- or axis-specific characterization experiments, and then averaged for the axes/qubits of relevance.\mdpg{778}

However, for DD~\cite{si:sun2024}, we use a modified approach that more accurately accounts for the Larmor resonance effects described above:\mdpg{780}
\begin{equation}
\begin{aligned}
\epsilon^{g}_{\mathrm{BIRB}} &= \epsilon_{\mathrm{Larmor}}^{g} + \epsilon_{Q_J}^{g} + \epsilon_{\mathrm{miscal}}^{g} + \epsilon_{\sigma_{\mathrm{w}}}^g \\
\epsilon_{\mathrm{Larmor}}^{g} &= \epsilon_{\mathrm{DD}}\left(t_{\mathrm{NN}}^{g}, N_{\mathrm{cycles}}^{g}, B \right) \times \left(1 / T_2^* \right)^{2}
\end{aligned}
\end{equation}
where \mdfakespace{}$\epsilon_{\mathrm{DD}}(\cdots)$\mdfakespace{} is an interpolated value from densely sampled simulations of DD errors (normalized by \mdfakespace{}$T_2^*$), \mdfakespace{}$t_{\mathrm{NN}}$\mdfakespace{} (``N-axis to N-axis time'') is the time between successive pulses on a single axis for the DD sequence, \mdfakespace{}$N_{\mathrm{cycles}}$\mdfakespace{} is the number of six-pulse cycles of DD applied, and \mdfakespace{}$B$\mdfakespace{} is the average magnetic field experienced by the device; all other terms are as described previously.\mdpg{788}

State preparation and measurement (SPAM) errors are taken directly from the measured assignment-fidelity error \mdfakespace{}$\epsilon_{\mathrm{SPAM}}$\mdfakespace{} of each readout qubit (Extended Data~Fig.~\mdreffig{op_errors_microscopic}a): \mdfakespace{}$4\times10^{-3}$\mdfakespace{} for two sites, and \mdfakespace{}$2\times10^{-3}$\mdfakespace{} for the third.\mdpg{790}
\begin{figure*}[tbp]
{\centering\includegraphics[width=\textwidth,height=0.6\textheight,keepaspectratio]{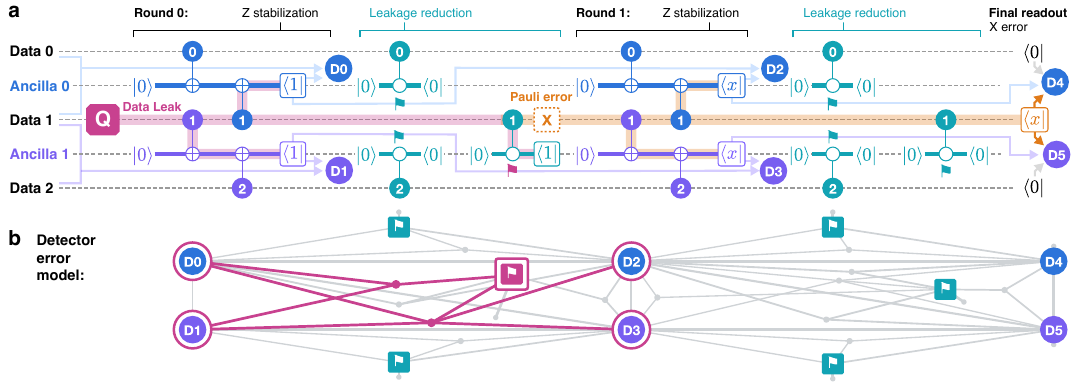}\par}
\par\smallskip
\mdcaptionstyle
\mdcaptiontitle{\textbf{\mdcapit{\mdsifiglabel{leakydem} Example of leakage in a detector error model.}}}
\mdcapit{A single leak in a small repetition code, and how it appears in the leakage-aware DEM.}
\textbf{\mdcapit{a,}}
\mdcapit{A distance\nobreakdash-3 repetition code with two rounds of \mdfakespace{}$Z$\mdfakespace{} stabilization, each followed by leakage reduction with DRIL on every data qubit.}
\mdcapit{In this example, Data 1 leaks ($Q$) before round 0.}
\mdcapit{The shaded path follows the fault through the gates: magenta while Data 1 is leaked, orange once leakage reduction has turned the leak into a Pauli error.}
\mdcapit{While leaked, Data 1 acts on its CNOTs like an \mdfakespace{}$X$\mdfakespace{} error, so both round\nobreakdash-0 checks read 1, and its DRIL sets the round\nobreakdash-0 herald.}
\mdcapit{DRIL returns it to the encoded space, which the DEM models as a random Pauli error, picked here to be an \mdfakespace{}$X$\mdfakespace{} error, which then flips both round\nobreakdash-1 checks and the final readout of Data 1; readouts marked \mdfakespace{}$x$\mdfakespace{} flip exactly when this \mdfakespace{}$X$\mdfakespace{} error is present.}
\textbf{\mdcapit{b,}}
\mdcapit{The leakage-aware DEM of this circuit, laid out in time order from left to right, built for illustration with uniform CNOT errors (half of them leakage) and readout errors.}
\mdcapit{Check detectors (D) sit on their ancilla rows and herald detectors (⚑) on their data rows.}
\mdcapit{Gray lines are error mechanisms and dots join the detectors of error mechanisms that flip more than two.}
\mdcapit{The leak contributes the two error mechanisms in magenta: one flips D0, D1 and the herald, and the other also flips D2 and D3; both are hyperedges.}
\par
\end{figure*}
\begin{figure}[tbp]
{\centering\includegraphics[width=\columnwidth,height=0.6\textheight,keepaspectratio]{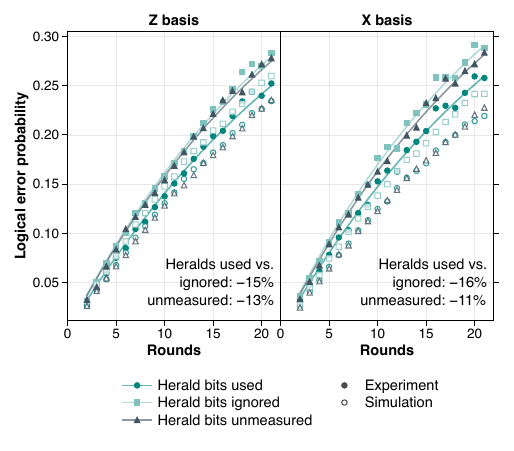}\par}
\par\smallskip
\mdcaptionstyle
\mdcaptiontitle{\textbf{\mdcapit{\mdsifiglabel{fig913heralds} Surface-code logical error with and without leakage heralds.}}}
\mdcapit{Logical error probability versus round for \mdfakespace{}$\ket{0}_{\mathrm{L}}$\mdfakespace{} ($Z$\mdfakespace{} basis, left) and \mdfakespace{}$\ket{+}_{\mathrm{L}}$\mdfakespace{} ($X$\mdfakespace{} basis, right) preparation, with herald bits used in decoding (circles), measured but ignored (squares), or not measured (triangles); the first two use the same data, while the last is a separate circuit, as in Fig.~3c.}
\mdcapit{Filled points are experimental results decoded with \texttt{\mdfakespace{}tesseract}, solid curves are fits to them with a constant per-round logical-error model, and hollow, lighter points are the event-based model's simulated LEPs.}
\mdcapit{The heralds reduce the LER by 15\% ($Z$) and 16\% ($X$) relative to ignoring them, and by 13\% and 11\% relative to not measuring them.}
\mdcapit{Fitted LERs, including cMWPM decoding, are listed in Table~\mdreftab{logical_error_rates}.}
\par
\end{figure}
The assignment fidelity is \mdfakespace{}$F=\tfrac12\left[P(0|0)+P(1|1)\right]$, where \mdfakespace{}$P(j|i)$\mdfakespace{} is the probability of recording \mdfakespace{}$j$\mdfakespace{} after preparing \mdfakespace{}$\ket{i}$, and \mdfakespace{}$\epsilon_{\mathrm{SPAM}}=1-F$.\mdpg{791}
In the absence of separate measurements of preparation and measurement errors, we divide \mdfakespace{}$\epsilon_{\mathrm{SPAM}}$\mdfakespace{} evenly between initialization and measurement.\mdpg{792}
We model an initialization error as loading a triplet, which lies in the leaked quadruplet with probability 2/3 and is an encoded \mdfakespace{}$\ket{1}$\mdfakespace{} otherwise.\mdpg{793}
A measurement error flips the recorded outcome.\mdpg{794}

\section{Detector-event fraction}\mdseclabel{S3}

Before decoding detector data to infer logical errors, we can first compare the rate of detection events between the experiment and the model across the implemented codes.\mdpg{798}
In Fig.~\mdreffig{defcompare}a, the average detector-event fraction (DEF) as well as the range between the least and most active detectors for each circuit is compared between experiment and simulation.\mdpg{799}
Overall the DEF for simulations is slightly lower than that of the experiments, with the color code showing the largest disagreement.\mdpg{800}
Since this is a coarse comparison, we also look at the DEFs by detector and round count for the surface code in Fig.~\mdreffig{defcompare}b.\mdpg{801}
We see good agreement in the relative scale and round-independence of the DEFs, but again the simulated DEFs are lower than those in experiment, specifically for the weight\nobreakdash-4 checks.\mdpg{802}

\section{Leakage-aware DEM construction}\mdseclabel{S4}
Here we detail how the leakage-aware DEMs summarized in Methods are constructed.\mdpg{813}

\begin{figure*}[tbp]
{\centering\includegraphics[width=\textwidth,height=0.6\textheight,keepaspectratio]{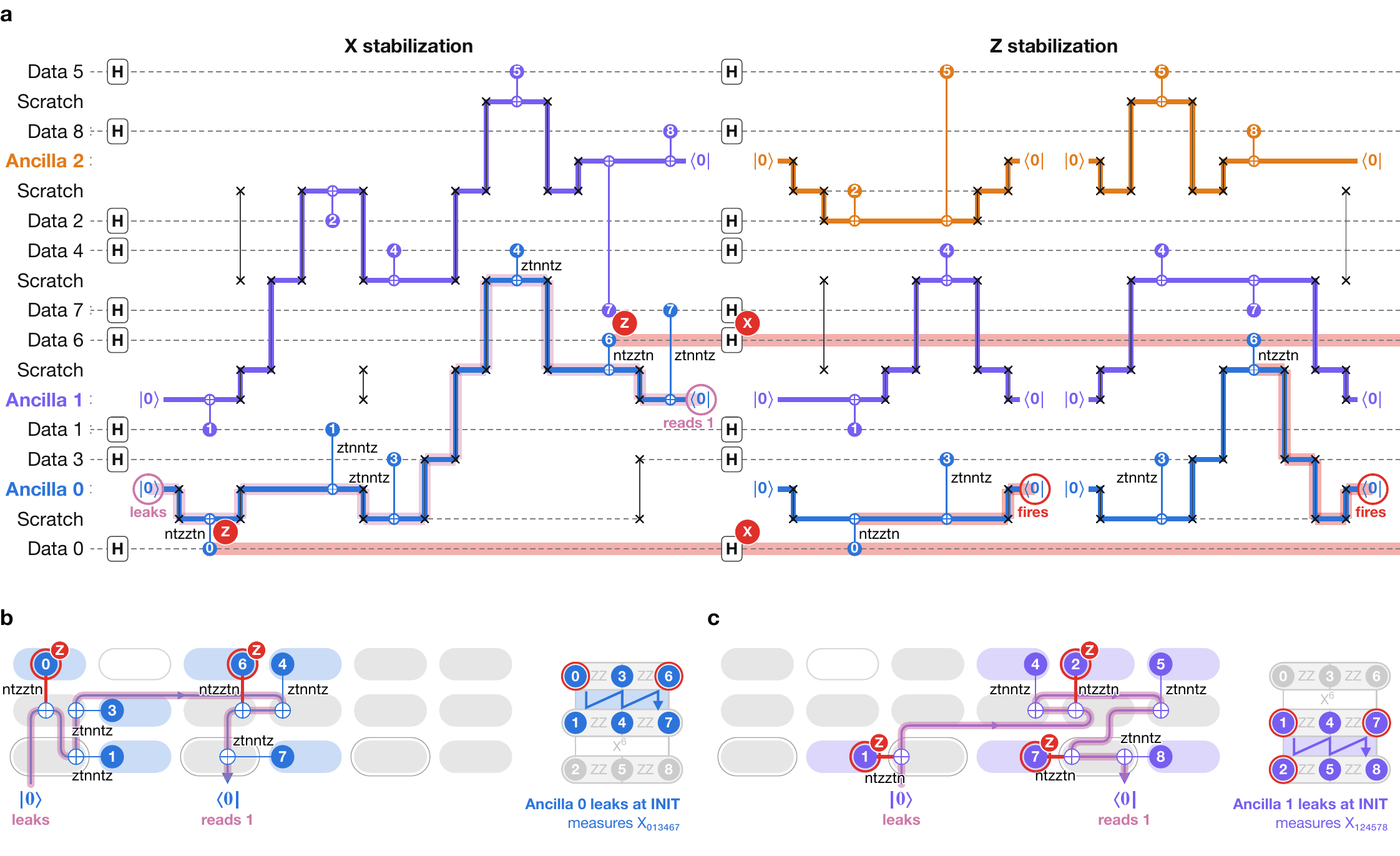}\par}
\par\smallskip
\mdcaptionstyle
\mdcaptiontitle{\textbf{\mdcapit{\mdsifiglabel{shorinitleak} Logical error from a single leaked \mdfakespace{}$X$-check ancilla in the \mdfakespace{}$\mdllb 9,1,3\mdrrb _{\mathrm{Shor}}$\mdfakespace{} circuit.}}}
\textbf{\mdcapit{a,}}
\mdcapit{One round of the \mdfakespace{}$\ket{0}_{\mathrm{L}}$\mdfakespace{} memory (the \mdfakespace{}$X$\mdfakespace{} wave and both \mdfakespace{}$Z$\mdfakespace{} waves), with Ancilla 0 leaked at initialization; the shaded path follows the leaked ancilla, and each CNOT of Ancilla 0 is labeled with its layout.}
\mdcapit{Its two `ntzztn' CNOTs apply \mdfakespace{}$Z$\mdfakespace{} to Data 0 and 6, which the Hadamards turn into \mdfakespace{}$X$\mdfakespace{} errors (shaded rows).}
\mdcapit{The leaked ancilla reads 1, and both \mdfakespace{}$Z$\mdfakespace{} checks that Ancilla 0 measures next, \mdfakespace{}$Z_{03}$\mdfakespace{} and \mdfakespace{}$Z_{36}$, fire.}
\textbf{\mdcapit{b, c,}}
\mdcapit{The same \mdfakespace{}$X$\mdfakespace{} wave on the device for a leak of Ancilla 0 (b, measuring \mdfakespace{}$X_{013467}$) or Ancilla 1 (c, measuring \mdfakespace{}$X_{124578}$), with CNOT layouts labeled and the data qubits that receive \mdfakespace{}$Z$\mdfakespace{} circled in red; insets show the stabilizer diagram with the same qubits circled.}
\mdcapit{In b, the errors on Data 0 and 6 become two of the three \mdfakespace{}$X$\mdfakespace{} operators of the logical operator \mdfakespace{}$X_0X_3X_6$\mdfakespace{} (the top row of the stabilizer diagram), and the decoder's correction adds the third.}
\mdcapit{In c, the errors on Data 1 and 7 do the same for \mdfakespace{}$X_1X_4X_7$\mdfakespace{} (the middle row), while the error on Data 2 is corrected on its own.}
\par
\end{figure*}
Leakage-aware DEMs are built from a circuit-level error model, which attaches an error channel to the qubits of each noisy operation.\mdpg{815}
Each channel is a set of mutually exclusive error events, each a tensor product of single-qubit operators from \mdfakespace{}$\{I, X, Y, Z, Q\}$, where \mdfakespace{}$Q$\mdfakespace{} denotes leakage out of the DFS (referring to the quadruplet of the leaked \mdfakespace{}$S_{\mathrm{ztn}}=3/2$\mdfakespace{} state).\mdpg{816}
As in the standard Pauli construction, each error event is propagated on its own, here as a frame of three bits per qubit \mdfakespace{}$(x, z, q)$\mdfakespace{} relative to the noiseless run.\mdpg{817}
Operations update the Pauli part of this frame deterministically, but some act on a leaked qubit randomly, which we model as a probability distribution over frame updates.\mdpg{818}
For example, an \mdfakespace{}$X$\mdfakespace{} error before a measurement always flips its outcome, whereas the readout of a leaked qubit is usually modeled as flipping its outcome stochastically, with 50\% probability (the DRIL heralds below are an exception).\mdpg{819}
As another example, RIL returns a leaked qubit to the encoded space with a random Pauli error.\mdpg{820}
Other random updates arise from how the entangling gates act on leaked states; because this action is generally not a Pauli, we approximate it by its Pauli part together with probabilistic frame updates.\mdpg{821}
An error event involving leakage therefore has several possible outcomes, each with its own probability and its own set of flipped detectors and logical observables (see Fig.~\mdreffig{leakydem}a below for an example).\mdpg{822}
Because outcomes from the same channel are mutually exclusive, those that flip the same set are added together and each distinct set becomes one error mechanism; error mechanisms from different channels are then treated as independent and merged when they flip the same set.\mdpg{823}
Because a leaked qubit can affect every gate it takes part in until it is removed, many of these error mechanisms flip more than two detectors, i.e.\@ are hyperedges (Fig.~\mdreffig{leakydem}b).\mdpg{824}
Leakage heralds fit naturally into this construction: each measured DRIL bit is added as a detector that fires when the DRIL encounters a leaked data qubit, so a fired herald marks the specific data qubit and round in which a leak was removed.\mdpg{825}
Error mechanisms caused by leakage therefore include the herald, whereas Pauli error mechanisms that flip the same checks do not, so the decoder can tell them apart.\mdpg{826}

Each error mechanism is computed as if its error event were the only one in the run.\mdpg{828}
This is exact for Pauli errors, which combine by XOR, but for leakage it neglects interactions with other errors and the mutual exclusivity of a leakage fault's outcomes.\mdpg{829}
\begin{figure*}[tbp]
{\centering\includegraphics[width=\textwidth,height=0.6\textheight,keepaspectratio]{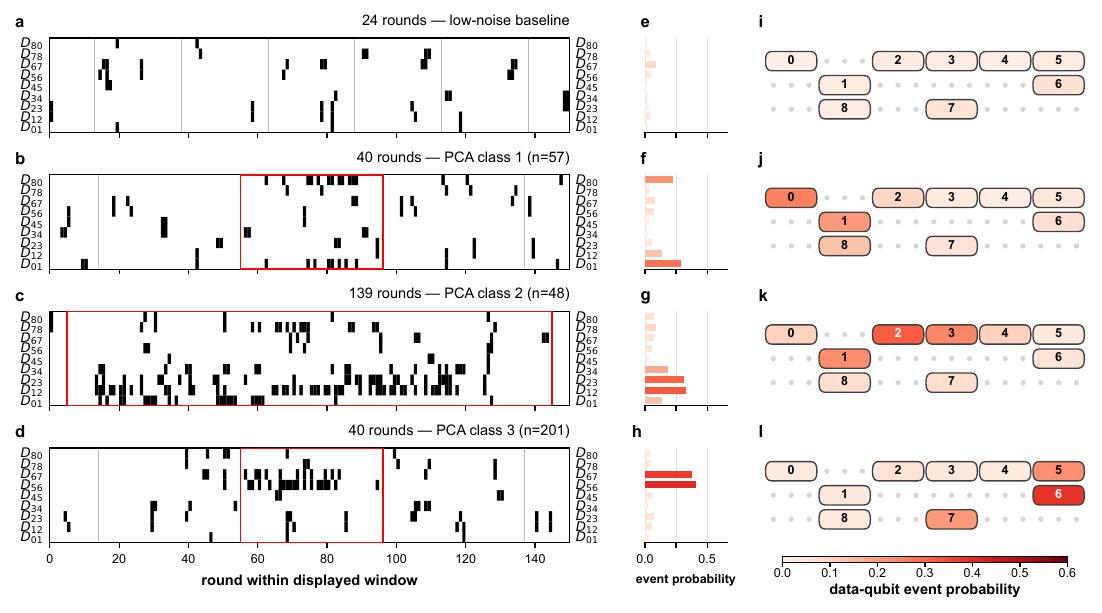}\par}
\par\smallskip
\mdcaptionstyle
\mdcaptiontitle{\textbf{\mdcapit{\mdsifiglabel{dci} Charge-reconfiguration events in detector carpets, detector marginals, and qubit heatmaps.}}}
\textbf{\mdcapit{a–d,}}
\mdcapit{Detector-event carpets for a low-noise baseline and three representative PCA classes.}
\mdcapit{The vertical axes are detectors and the horizontal axes are sequential rounds of syndrome extraction; white pixels indicate no event and black pixels indicate a changed syndrome measurement.}
\mdcapit{Gray lines separate experimental shots, and red boxes identify the centered representative shot in each outlier example.}
\textbf{\mdcapit{e–h,}}
\mdcapit{Detector-event marginals for the corresponding rows.}
\mdcapit{The baseline averages over the five shots shown in a, while PCA class values average every shot assigned to that class.}
\textbf{\mdcapit{i–l,}}
\mdcapit{Data-qubit-referred event probabilities for the corresponding rows.}
\mdcapit{We average the two neighboring detector probabilities for each data qubit, with the shared colorbar below l giving this probability.}
\mdcapit{The maps suggest the spatial regions affected by each class, although the inferred locations are not exact because errors can arise on ancillae, and qubits can move during syndrome extraction.}
\par
\end{figure*}
We also omit seepage, the return of qubits from leaked states into encoded states, because modeling it would add another random frame update at every step a qubit is leaked.\mdpg{830}
Instead, we assume a leak persists until a reset, RIL or DRIL removes it, which happens to every qubit in each round.\mdpg{831}
Finally, the leakage probability of each channel is fixed and independent of the qubit state.\mdpg{832}
Note that this construction describes only the DEM given to the decoder and not our simulations (Methods, `Simulation model'), which sample each shot from the event-based error model with all of its error events acting together and include the effects omitted here, such as seepage.\mdpg{833}
Ongoing work aims to quantify the cost of these approximations and to develop decoder models that capture more of the leakage dynamics.\mdpg{834}

Fig.~\mdreffig{leakydem} illustrates this construction, following a single leak through a small repetition code.\mdpg{836}

\section{Logical performance}\mdseclabel{S5}
Using these DEMs and the two decoders described in Methods, we now collect the logical error rates for all experiments, beginning with the effect of leakage heralds on the surface code.\mdpg{856}

\subsection{Surface code with and without leakage heralds}\mdseclabel{S5.A}
For the surface code we provide data with and without leakage heralds (Fig.~\mdreffig{fig913heralds}).\mdpg{860}
As with the distance\nobreakdash-9 repetition code in the main text, these come from two datasets, one with DRIL bits measured and one without, and the former is decoded both with and without the herald bits.\mdpg{861}

\subsection{Logical error rates}\mdseclabel{S5.B}
Table~\mdreftab{logical_error_rates} lists the fitted experimental and simulated LERs for every experiment and both decoders, and Table~\mdreftab{repetition_code_lambdas} the repetition-code suppression factors \mdfakespace{}$\Lambda$.\mdpg{873}

\begin{table*}[tbp]
\small
\begin{adjustbox}{max width=\textwidth,center}
\begin{tabular}{llllllll}
\toprule
Code & Decoder & Exp. \mdfakespace{}$Z$ & Exp. \mdfakespace{}$X$ & Exp. avg. & Sim. \mdfakespace{}$Z$ & Sim. \mdfakespace{}$X$ & Sim. avg. \\
\midrule
$\mdllb 9,1,3\mdrrb _{\mathrm{surface}}$, heralds used & tesseract & 0.01624(14) & 0.01716(16) & 0.01670(10) & 0.01485(6) & 0.01397(5) & 0.01441(4) \\
 & cMWPM & 0.01813(17) & 0.01900(19) & 0.01857(13) & 0.01652(8) & 0.01549(6) & 0.01601(5) \\
$\mdllb 9,1,3\mdrrb _{\mathrm{surface}}$, heralds ignored & tesseract & 0.01913(15) & 0.0203(2) & 0.01974(13) & 0.01704(6) & 0.01592(6) & 0.01648(5) \\
 & cMWPM & 0.02194(19) & 0.0227(2) & 0.02230(15) & 0.01931(11) & 0.01777(9) & 0.01854(7) \\
$\mdllb 9,1,3\mdrrb _{\mathrm{surface}}$, heralds unmeasured & tesseract & 0.01866(14) & 0.01937(15) & 0.01901(10) & 0.01459(7) & 0.01401(5) & 0.01430(4) \\
 & cMWPM & 0.02163(19) & 0.02219(19) & 0.02191(13) & 0.01666(11) & 0.01569(8) & 0.01617(7) \\
$\mdllb 9,1,3\mdrrb _{\mathrm{Shor}}$ & tesseract & 0.0229(2) & 0.0190(2) & 0.02094(16) & 0.01359(5) & 0.01102(2) & 0.01231(3) \\
 & cMWPM & 0.0245(2) & 0.0217(3) & 0.02312(17) & 0.01441(6) & 0.01249(4) & 0.01345(4) \\
$\mdllb 7,1,3\mdrrb _{\mathrm{color}}$ & tesseract & 0.0757(7) & 0.0771(7) & 0.0764(5) & 0.0397(3) & 0.0416(2) & 0.04065(19) \\
 & cMWPM & 0.0897(9) & 0.0918(14) & 0.0908(9) & 0.0571(6) & 0.0569(7) & 0.0570(4) \\
$[9,1,9]$, heralds used & tesseract & ${8.7(1.3)\times 10^{-7}}$ & – & – & ${4.7(7)\times 10^{-7}}$ & – & – \\
 & cMWPM & ${8.8(1.3)\times 10^{-7}}$ & – & – & ${5.1(8)\times 10^{-7}}$ & – & – \\
$[9,1,9]$, heralds ignored & tesseract & ${1.98(19)\times 10^{-6}}$ & – & – & ${1.24(11)\times 10^{-6}}$ & – & – \\
 & cMWPM & ${2.00(19)\times 10^{-6}}$ & – & – & ${1.24(11)\times 10^{-6}}$ & – & – \\
$[9,1,9]$, heralds unmeasured & tesseract & ${1.8(4)\times 10^{-6}}$ & – & – & ${6.1(7)\times 10^{-7}}$ & – & – \\
 & cMWPM & ${1.8(4)\times 10^{-6}}$ & – & – & ${5.9(7)\times 10^{-7}}$ & – & – \\
Stability, \mdfakespace{}$\mathrm{LEP}(n_{\mathrm{rounds}})$ & tesseract & $0.144(7)\cdot 2.49(4)^{-n_{\mathrm{rounds}}}$ & – & – & $0.297(13)\cdot 3.16(4)^{-n_{\mathrm{rounds}}}$ & – & – \\
 & cMWPM & $0.142(7)\cdot 2.48(3)^{-n_{\mathrm{rounds}}}$ & – & – & $0.296(13)\cdot 3.15(4)^{-n_{\mathrm{rounds}}}$ & – & – \\
\bottomrule
\end{tabular}
\end{adjustbox}
\par\medskip
\par\smallskip
\mdcaptionstyle
\mdcaptiontitle{\textbf{\mdcapit{\mdsitablabel{logical_error_rates} Logical error rates and stability fit.}}}
\mdcapit{LER per round in the \mdfakespace{}$Z$\mdfakespace{} and \mdfakespace{}$X$\mdfakespace{} bases and their average for the quantum and repetition codes, and the fitted logical error probability \mdfakespace{}$\mathrm{LEP}(n_{\mathrm{rounds}})$\mdfakespace{} after \mdfakespace{}$n_{\mathrm{rounds}}$\mdfakespace{} rounds for the stability experiment, for the experiment and for the event-based model simulation.}
\mdcapit{The stability entry is the initial exponential decay of \mdfakespace{}$\mathrm{LEP}(n_{\mathrm{rounds}})$\mdfakespace{} with the number of syndrome-extraction rounds (Fig.~4), \mdfakespace{}$A s^{-n_{\mathrm{rounds}}}$\mdfakespace{} with \mdfakespace{}$s$\mdfakespace{} the factor by which it falls per added round.}
\mdcapit{All decoded with the leakage-aware DEMs.}
\mdcapit{LER uncertainties are \mdfakespace{}$\pm 1\sigma$\mdfakespace{} from a bootstrap over round counts (Methods); the stability uncertainties are fit standard errors.}
\par
\end{table*}

\begin{table}[tbp]
\small
\begin{adjustbox}{max width=\columnwidth,center}
\begin{tabular}{llll}
\toprule
Herald configuration & Decoder & Exp. \mdfakespace{}$\Lambda$ & Sim. \mdfakespace{}$\Lambda$ \\
\midrule
Heralds used & tesseract & 11.95(11) & 13.28(16) \\
 & cMWPM & 12.16(13) & 13.29(16) \\
Heralds ignored & tesseract & 9.11(9) & 10.58(14) \\
 & cMWPM & 9.10(10) & 10.45(13) \\
Heralds unmeasured & tesseract & 9.48(11) & 11.64(15) \\
 & cMWPM & 9.39(12) & 11.58(14) \\
\bottomrule
\end{tabular}
\end{adjustbox}
\par\medskip
\par\smallskip
\mdcaptionstyle
\mdcaptiontitle{\textbf{\mdcapit{\mdsitablabel{repetition_code_lambdas} Repetition-code suppression factors.}}}
\mdcapit{Fitted \mdfakespace{}$\Lambda$\mdfakespace{} values for the repetition code under each leakage-herald configuration, for the experiment and the event-based model simulation, decoded with \texttt{\mdfakespace{}tesseract} and cMWPM.}
\mdcapit{Uncertainties are \mdfakespace{}$\pm 1\sigma$\mdfakespace{} from a bootstrap over round counts (Methods).}
\par
\end{table}

\subsection{\texorpdfstring{Ancilla-initialization leakage in the \mdfakespace{}$\mdllb 9,1,3\mdrrb _{\mathrm{Shor}}$\mdfakespace{} circuit}{Ancilla-initialization leakage in the [[9,1,3]]\textunderscore{}Shor circuit}}\mdseclabel{S5.C}
The main text notes that our Shor circuit is particularly sensitive to leakage during ancilla initialization.\mdpg{921}
Here we trace this sensitivity to a single leakage fault (Fig.~\mdreffig{shorinitleak}).\mdpg{922}

When its target ancilla is leaked, a CNOT applies \mdfakespace{}$Z$\mdfakespace{} to its control in the `ntzztn' layout and the identity in the `ztnntz' layout (Methods, `Encoded qubit conventions').\mdpg{924}
In our Shor circuit, each weight\nobreakdash-6 \mdfakespace{}$X$\mdfakespace{} stabilizer is measured by a single ancilla (Extended Data~Fig.~\mdreffig{fig913shor}).\mdpg{925}
A leak of one of these ancillae at initialization therefore acts as a hook error: its `ntzztn' CNOTs apply \mdfakespace{}$Z$\mdfakespace{} to only some of the stabilizer's data qubits.\mdpg{926}
In the \mdfakespace{}$\ket{0}_{\mathrm{L}}$\mdfakespace{} memory the \mdfakespace{}$Z$\mdfakespace{} checks catch these errors, but the most likely correction leaves a logical operator.\mdpg{927}
The \mdfakespace{}$\ket{+}_{\mathrm{L}}$\mdfakespace{} memory is not affected, since these errors do not change its logical state.\mdpg{928}
Which data qubits a leaked ancilla reaches is set by the circuit, through the layout of each of its CNOTs, rather than by the code.\mdpg{929}
With an initialization error of \mdfakespace{}$2\times10^{-3}$\mdfakespace{} for each of these two ancillae, two thirds of it leakage (Sec.~\mdrefsec{Operation error attribution}), this mechanism adds about \mdfakespace{}$2.7\times10^{-3}$\mdfakespace{} per round to the predicted Shor \mdfakespace{}$\ket{0}_{\mathrm{L}}$\mdfakespace{} LER.\mdpg{930}

The color- and surface-code circuits also mix `ntzztn' and `ztnntz' CNOTs.\mdpg{932}
However, these ancilla leakage faults are correctable in the color- and surface-code circuits, and harmless in the repetition code.\mdpg{933}
We can correct this fault in the Shor code by exchange-sequence engineering: constructing entangling gates whose leakage propagation is consistent across layouts, so that a leaked ancilla propagates a stabilizer in the same way a Pauli error on the ancilla would.\mdpg{934}

\section{Metastable charge configurations}\mdseclabel{S6}
The logical error rates above are reasonably well described by our local error model, but the stability experiment (main text, Fig.~4) reveals errors that it does not capture.\mdpg{950}
We detect exceptionally rare events ($6.6(8) \times 10^{-6}$\mdfakespace{} probability per round of SE) of elevated detector-event fractions using the stability measurements referenced in the main text.\mdpg{951}
We define any shot that has at least one detector with a DEF above 30\% as an event.\mdpg{952}
For the following analysis, we only consider shots with at least 40 rounds of syndrome extraction, as lower round counts can have elevated DEFs due to outliers in random Pauli noise.\mdpg{953}
The cutoff value of 30\% is fairly ad hoc: by inspection, we found that lower cutoffs would capture shots that did not look unusual, while higher cutoffs could miss shots that had a decoding failure.\mdpg{954}
A more sophisticated categorization method for identifying events from the detector data, possibly using a supervised machine learning approach, is left as future work.\mdpg{955}

For this test system, we can inspect detector carpets, i.e.\@ images of detector events versus detector and round (Fig.~\mdreffig{dci}a), and find that these events cluster into several ``types'' with highly elevated detector-event fractions following different spatial patterns.\mdpg{957}
Principal component analysis (PCA) suggests the events come in three such patterns (Fig.~\mdreffig{dci}b–d).\mdpg{958}
These events can last for multiple shots (typically 1--10), though an active charge reset (described at the end of this section) reduces their typical lifetime to a single shot, with only 3\% of events surviving between shots.\mdpg{959}
We believe these errors are due to the system being driven into a metastable charge configuration~\cite{si:biesinger2015}, e.g.\@ one with the wrong number of electrons on a dot.\mdpg{960}
This would have a catastrophic effect on any qubit supported by an affected quantum dot, which would no longer be well defined, and would also degrade performance of nearby qubits due to Coulomb-induced charge displacement.\mdpg{961}
The impact on exchange error for more distant qubits additionally depends on subtle details of the exchange landscape sensitivity.\mdpg{962}

The assignment of these phenomena to metastable charge configurations follows from several pieces of evidence.\mdpg{981}
First, we observe moderate coincident shifts in the readout current that are consistent with electron numbers changing near those locations.\mdpg{982}
This has been seen more acutely on other systems or tune-up configurations where such events happen on the front rail.\mdpg{983}
Second, we can induce or amplify this effect by realizing exchange with biases near the boundary of the single-electron charge-occupancy ground state.\mdpg{984}
Finally, the lifetime of these deleterious events is reduced by active charge reset between shots.\mdpg{985}

Between shots of all code experiments, we actively reset the charge state of the device by stepwise increasing the bias on all exchange gates by roughly 50~mV.\mdpg{987}
We start at the edge of the device (the gates coupling the qubit dots to the electron reservoirs), then step inward gate by gate.\mdpg{988}
Once this sequence reaches all dots, we invert the process.\mdpg{989}
The current implementation uses several µs per shot, though it can likely be made much faster.\mdpg{990}

\onecolumngrid


\end{document}